\documentclass[aps,prd,12pt,onecolumn,notitlepage,superscriptaddress,nofootinbib,floatfix,longbibliography]{revtex4-2}
\usepackage[T1]{fontenc}
\usepackage{needspace}
\usepackage{lmodern}
\usepackage[a4paper,margin=1.5cm,top=1.85cm,bottom=2cm]{geometry}
\usepackage{amsmath,amssymb,mathtools,bm,graphicx,booktabs,microtype,xcolor}
\definecolor{navy}{RGB}{28,57,116}
\usepackage[colorlinks=true,linkcolor=navy,citecolor=navy,urlcolor=navy]{hyperref}
\hypersetup{pdftitle={Black holes in quadratic bumblebee gravity},pdfauthor={A. A. Araujo Filho}}
\graphicspath{{figures/}}
\newcommand{\dd}{\mathrm{d}}
\newcommand{\ep}{\varepsilon}
\newcommand{\eq}[1]{Eq.~\eqref{#1}}
\newcommand{\fig}[1]{Fig.~\ref{#1}}
\newcommand{\rh}{r_{\mathrm{H}}}
\newcommand{\rp}{r_{\mathrm{ph}}}
\newcommand{\ri}{r_{\mathrm{ISCO}}}
\newcommand{\bc}{b_{\mathrm c}}
\newcommand{\Om}{\Omega_{\mathrm{ph}}}
\newcommand{\Lam}{\Lambda_{\mathrm{ph}}}
\newcommand{\sq}{\mathcal{Q}}

\newcommand{\cD}{\mathcal{D}}
\newcommand{\cL}{\mathcal{L}}
\newcommand{\cE}{\mathcal{E}}
\newcommand{\pair}[3]{\begin{figure}[tbp]\centering\includegraphics[width=.992\linewidth]{#1.pdf}\caption{#2}\label{#3}\end{figure}}
\begin{document}
\renewcommand{\baselinestretch}{1.12}\normalsize
\raggedbottom

\title{Black holes in quadratic bumblebee gravity}

\author{A. A. Ara\'ujo Filho}
\email{dilto@fisica.ufc.br}
\affiliation{Departamento de F\'isica, Universidade Federal da Para\'iba, Caixa Postal 5008, 58051--970, Jo\~ao Pessoa, Para\'iba, Brazil.}
\affiliation{Departamento de F\'isica, Universidade Federal de Campina Grande, Caixa Postal 10071, 58429--900 Campina Grande, Para\'iba, Brazil.}
\affiliation{Center for Theoretical Physics, Khazar University, 41 Mehseti Street, Baku, AZ-1096, Azerbaijan.}

\author{N.~Heidari}
\email{heidari.n@gmail.com }

\affiliation{Departamento de F\'isica, Universidade Federal de Campina Grande, Caixa Postal 10071, 58429--900 Campina Grande, Para\'iba, Brazil.}

\author{V. B. Bezerra}
\email{valdir@fisica.ufpb.br}
\affiliation{Departamento de F\'isica, Universidade Federal da Para\'iba, Caixa Postal 5008, 58051--970, Jo\~ao Pessoa, Para\'iba, Brazil.}

\affiliation{Center for Theoretical Physics, Khazar University, 41 Mehseti Street, Baku, AZ-1096, Azerbaijan.}

\begin{abstract}
Can the trajectory of a photon distinguish a timelike bumblebee vacuum from a null or a spacelike one? We address this question for static, spherically symmetric black holes in metric quadratic gravity. At the minimum of the potential, the curvature squared terms preclude the conical solution of Casana \textit{et al.} for a closed bumblebee one form. Nevertheless, we obtain an exact solution in which a nonzero field strength sustains the same geometry for all three vacua. For nondegenerate data and exteriors, analytic in inverse radius at infinity, the equations fix the Coulomb profile up to the sign of its amplitude. When the norm varies, we derive the exterior order by order at fixed mass parameter and solid angle. In our examples, a photon at a given impact parameter returns in the timelike case and is captured in the other two. This distinction persists through sixth order. Moreover, the curvature squared terms modify the horizon area, although their direct contributions to the surface gravity cancel at first order. We relate the shift in surface gravity to those of the shadow radius and the instability rate of the photon orbit. We obtain the fundamental frequency and time evolution of the scalar quadrupole. Finally, we discuss the bounds from planetary precession, the Shapiro delay, the orbit of S2 and the shadow of Sagittarius A*.
\end{abstract}
\maketitle
\begingroup
\makeatletter
\let\l@subsection\@gobbletwo
\let\l@subsubsection\@gobbletwo
\def\l@f@section{\addpenalty{\@secpenalty}}
\def\toc@@font{\fontsize{9.8pt}{10.8pt}\selectfont}
\makeatother
\vspace{-1.3em}
\tableofcontents
\endgroup
\clearpage

\section{Introduction}

Let us consider two photons with the same impact parameter, one approaching a Schwarzschild black hole and the other approaching the black hole obtained by Casana \textit{et al.}~\cite{Casana}. For equal mass parameters, a photon that escapes in the former spacetime also escapes in the latter. However, the two photons generally return at different angles. Once time is normalized at infinity, the temporal component of the metric is the same in both geometries and fixes the same turning radius. The radial component, in turn, affects the angle swept out by each photon. For a massive particle, the radius of the innermost stable circular orbit is unchanged, whereas the angle between successive pericenters depends on the breaking of Lorentz symmetry.

When the bumblebee field has both temporal and radial components, it turns out that timelike, null and spacelike vacuum expectation values (VEVs) can give rise to the same exterior geometry~\cite{LiuVEVs,ZhuVEVs}. In this case, even the complete trajectory of a photon is insufficient to distinguish the three vacua. Does this degeneracy persist when the gravitational action includes terms quadratic in the curvature?

The possibility that a tensor field acquires a nonzero VEV emerged in the study of spontaneous Lorentz symmetry breaking in string theory~\cite{KSamuel89}. Its gravitational consequences were subsequently investigated within the Standard Model Extension~\cite{Kostelecky04,BaileyK06,KosteleckyLi21}. In the bumblebee model a vector field acquires a preferred norm through a potential. The excitations tangent to the set of minima and those changing the norm play different roles in the field equations~\cite{BluhmK05,BluhmFung08}. Moreover, the kinetic term and the choice of potential determine the constraints on the vector degrees of freedom~\cite{BluhmGagne08}. In particular, imposing the vacuum norm in the action before variation can remove an equation that constrains the curvature.

Bertolami and P\'aramos initially studied static vacuum configurations~\cite{BertolamiFlight}. The solution of Casana \textit{et al.}~\cite{Casana} made it possible to relate a purely radial spacelike VEV to the classical tests of general relativity (GR). Extensions included a cosmological constant~\cite{MalufCosmo} and a prescription for generating solutions from a gradient bumblebee field~\cite{PoulisGradient,OvcharenkoGenerating}. Xu, Liang and Shao~\cite{XuStatic} showed that the radial vector equation distinguishes configurations with a vanishing radial component of the field from those with a vanishing radial eigenvalue of the Ricci tensor. In particular, a timelike field can have a nonzero radial component even at fixed norm~\cite{LiTimelike,YangTemporal}.

More recently, exact solutions with lightlike and spacelike VEVs were obtained in Ref.~\cite{LiuVEVs}. Zhu and Li~\cite{ZhuVEVs} classified spherical vacua in a theory with a coupling to the Ricci tensor. In addition to the conical solutions, they obtained the Schwarzschild metric supported by a nontrivial timelike field. Their subsequent investigation included an independent coupling of the vector norm to the Ricci scalar~\cite{ZhuExtended}. It is important to mention that a constant norm does not imply a vanishing field strength. At a particular value of the coupling, a Coulomb term in the temporal component can leave the metric unchanged~\cite{ZhuVEVs,ZhuExtended,AABorn26}.

The norm may also vary throughout the exterior and approach its vacuum value only at infinity. Spherical solutions away from the minimum have been studied for several choices of the potential~\cite{BaileyAway}. Besides the potential, electric and magnetic fields can affect the radial profiles of the metric and the bumblebee field~\cite{LiuCharged,LiLuNLED,AABorn26,AAdyonic26}. In the dyonic solution of Ref.~\cite{AAdyonic26}, the interaction with electrodynamics and the chosen potential support a term proportional to $1/r$ in the norm. In the present case, the radial bumblebee equation determines this departure directly from the curvature, in the absence of an electromagnetic source.

A radial oneform may be singular at the horizon even in coordinates in which the metric is regular. This issue enters the thermodynamics of bumblebee black holes~\cite{AnThermo,MaiThermo} and the construction of configurations with both temporal and radial components~\cite{AAdyonic26}.

In metric--affine gravity, varying the connection and the metric independently introduces an auxiliary geometry whose relation to the physical metric modifies the vacuum solutions~\cite{AAmetricAff23,AArotating24,AAgeneral26}. The corresponding effects on light propagation, scattering, particle creation and neutrino motion have been explored in Refs.~\cite{AAtraces24,HeidariScatt24,AAevap25,ShiNeutrino25}. In the present work we adopt the metric formulation, with the Levi--Civita connection of the physical metric.

In quadratic gravity, the higher derivatives that improve the ultraviolet behavior of the graviton propagator introduce additional modes in the classical theory~\cite{Stelle1977,Stelle1978,Salvio2018}. The Schwarzschild spacetime continues to solve the vacuum equations since its Ricci tensor vanishes. However, L\"u \textit{et al.}~\cite{Lu2015a,Lu2015b} demonstrated the existence of additional static black holes with vanishing Ricci scalar and nonvanishing Ricci tensor. The relation to massive tensor perturbations, analytic approximations to the metric and series constructions of the exterior were subsequently investigated in Refs.~\cite{Lu2017,Kokkotas2017,Svarc2018,Podolsky2020}. In the presence of electric charge, both perturbative and numerical solutions have been obtained~\cite{Matyjasek2004,Lin2017,Pravda2024}. In conformal gravity, an algebraic constraint relates the constant term in the metric to the Coulomb amplitude~\cite{Riegert1984,Mannheim1991,LiConformal2013}.

In the classical sector of quadratic bumblebee gravity, Alfaia \textit{et al.}~\cite{AlfaiaQuadratic} obtained a Schwarzschild exterior for a radial field by setting the coupling to the Ricci tensor to zero. Taking into account this coupling brings out an important difference between Schwarzschild spacetime and the solution of Casana \textit{et al.}~\cite{Casana}. In the latter, the temporal and radial eigenvalues of the Ricci tensor vanish, whereas the angular eigenvalues are nonzero. The contraction of the Ricci tensor with the bumblebee field can therefore vanish even when the curvature squared terms contribute to the metric equations.

Can the bumblebee field itself compensate for this contribution? Initially, we allow its temporal component to vary at the minimum of the potential. Subsequently, we let the radial vector equation determine the departure of the norm from its vacuum value. In this manner, we can compare the three vacua at the same mass parameter and solid angle.

Quasinormal modes, late time tails and polarization dependent effects have been investigated for several bumblebee geometries~\cite{OliveiraQNMs,ZhangTails,LiuIsospectral,LiChargedQNMs}. For the conical geometry with a mixed VEV, Ref.~\cite{AAtests26} addressed geodesics, time evolution and weak field bounds. In quadratic gravity, a test field probes the exterior metric~\cite{Zinhailo2018}, while the dynamics of the gravitational perturbations also depend on the additional propagating modes~\cite{HeldZhang2023,Gannouji2026}. In bumblebee gravity, metric and vector perturbations can also couple~\cite{Maluf14,LiangWaves,MaiOdd,AAgw26,AApalatini26}. We use the same minimally coupled scalar field in all three vacua to isolate the effect of the geometry on the oscillation frequency.

The perihelion advance measures an angle accumulated during a complete radial oscillation~\cite{Casana,AAtests26}. In contrast, the radio link to Cassini measured a change in frequency as the line of sight passed close to the Sun~\cite{Shapiro1964,Bertotti2003}. The conversion of this measurement into a bound depends on the reference geometry used for light propagation~\cite{AAgeneral26,Ashby2010}. Moreover, planetary ephemerides constrain departures from a model that already includes relativistic effects~\cite{Verma2014,Park2017,FiengaMinazzoli2024}. We derive the combinations of metric coefficients entering each observable and specify the conditions under which the exterior solution can be applied to the Sun.

We derive the field equations in Sec.~\ref{theory} and the exact and perturbative solutions in Secs.~\ref{exact} and~\ref{deform}, respectively. Sections~\ref{horizons}, \ref{orbits} and~\ref{waves} address horizons, geodesics and scalar perturbations. We discuss the observational bounds in Sec.~\ref{bounds} and conclude in Sec.~\ref{conclusions}.

\section{Quadratic gravity coupled to the bumblebee field}\label{theory}

\subsection{Covariant equations}

We use the signature $(-,+,+,+)$, natural units $c=\hbar=1$ and the convention $R^\rho{}_{\sigma\mu\nu}V^\sigma=[\nabla_\mu,\nabla_\nu]V^\rho$ for a vector $V^\sigma$. The covariant derivative $\nabla_\mu$ is compatible with the metric $g_{\mu\nu}$, whose determinant is $g$. The Ricci tensor is $R_{\mu\nu}=R^\rho{}_{\mu\rho\nu}$ and $R=g^{\mu\nu}R_{\mu\nu}$. We consider the classical action of Sec.~IV of Ref.~\cite{AlfaiaQuadratic}, written in our conventions as
\begin{equation}
 S=\int\dd^4x\sqrt{-g}\left[\alpha R+\beta R^2+\gamma R_{\mu\nu}R^{\mu\nu}
 +x B^\mu B^\nu R_{\mu\nu}+y X R-\frac14 B_{\mu\nu}B^{\mu\nu}-V(X)\right],
 \label{action}
\end{equation}
where $B_\mu$ is the bumblebee one form, $B_{\mu\nu}=\partial_\mu B_\nu-\partial_\nu B_\mu$, $X=B_\mu B^\mu$ and $V(X)=\lambda(X-s)^2/4$ with $\lambda>0$. The signed parameter $s$ denotes the value of $X$ at the minimum. For $b>0$, the choices $s=-b^2$ and $s=b^2$ describe timelike and spacelike vacua, respectively. For $s=0$ we consider a nonzero asymptotically null field, although the zero vector also minimizes the potential. Varying $s$ changes the potential. A Lorentz transformation preserves the norm of a given VEV.

The coefficient $\alpha$ has dimensions of inverse length squared, as do $X$ and $s$. The constants $\beta$, $\gamma$, $x$, $y$ and $\lambda$ are dimensionless. In the absence of the vector couplings, the conventional Einstein normalization is $\alpha=1/(16\pi G)$, where $G$ is Newton's constant. In the basis of Eq.~(22) of Ref.~\cite{AlfaiaQuadratic}, $x$ and $y$ multiply $B^\mu B^\nu R_{\mu\nu}$ and $XR$, respectively. In the traceless basis of Eq.~(2) of the same reference, the same contraction gives $x=\xi_1$ and $y=\xi_2-\xi_1/4$ at fixed curvature convention. Appendix~\ref{longitudinal} examines the effect of the longitudinal operator present in the perturbative action of that reference and absent from \eq{action}.

Varying \eq{action} with respect to $B_\nu$ at fixed metric gives
\begin{equation}
 \nabla_\mu B^{\mu\nu}-\lambda(X-s)B^\nu+2x B_\mu R^{\mu\nu}+2y R B^\nu=0 .
 \label{beq}
\end{equation}
In deriving \eq{beq}, we used $\delta X=2B^\nu\delta B_\nu$. In contrast, in the metric variation we keep the covariant components of $B_\mu$ fixed, so that $\delta X=B_\mu B_\nu\delta g^{\mu\nu}$. This difference accounts for a contribution proportional to $R B_\mu B_\nu$ which would be lost by setting $X=s$ in the action.

To display the metric equation, let $P_{\mu\nu}$ be any symmetric tensor. The coefficient of $\delta g^{\mu\nu}$ obtained by integrating $P^{\rho\sigma}\delta R_{\rho\sigma}$ twice by parts is
\begin{equation}
 \cD_{\mu\nu}[P]=\frac12\left[\Box P_{\mu\nu}+g_{\mu\nu}\nabla_\rho\nabla_\sigma P^{\rho\sigma}
 -\nabla_\rho\nabla_\mu P^\rho{}_\nu-\nabla_\rho\nabla_\nu P^\rho{}_\mu\right],
 \label{dop}
\end{equation}
where $\Box=\nabla_\rho\nabla^\rho$. For $P_{\mu\nu}=\Phi g_{\mu\nu}$, where $\Phi$ is a scalar, \eq{dop} reduces to $(g_{\mu\nu}\Box-\nabla_\mu\nabla_\nu)\Phi$. Define $C_{\mu\nu}=B_\mu B_\nu$, $\Phi=\alpha+2\beta R+yX$ and $\cL_g=\alpha R+\beta R^2+\gamma R_{\rho\sigma}R^{\rho\sigma}+x C^{\rho\sigma}R_{\rho\sigma}+yXR$. The metric equation becomes
\begin{equation}
\begin{aligned}
&\Phi R_{\mu\nu}-\frac12 g_{\mu\nu}\cL_g
+(g_{\mu\nu}\Box-\nabla_\mu\nabla_\nu)\Phi
+2\gamma R_{\mu\rho}R_\nu{}^\rho
\\
&\quad+2x B_{(\mu}R_{\nu)\rho}B^\rho
+y R C_{\mu\nu}
+\cD_{\mu\nu}[2\gamma\,\mathrm{Ric}+x C]
=\frac12 T_{\mu\nu}^{B},
\end{aligned}
\label{metriceq}
\end{equation}
where $\mathrm{Ric}$ denotes the Ricci tensor and parentheses symmetrize the enclosed indices with weight one half. The stress tensor on the right hand side of \eq{metriceq} is
\begin{equation}
 T_{\mu\nu}^{B}=B_{\mu\rho}B_\nu{}^\rho-\frac14g_{\mu\nu}B_{\rho\sigma}B^{\rho\sigma}
 -g_{\mu\nu}V(X)+\lambda(X-s)B_\mu B_\nu .
 \label{stress}
\end{equation}
The normalization of \eq{action} fixes the factor multiplying \eq{stress}. In particular, for $\beta=\gamma=x=y=0$ and $\alpha=1/(16\pi G)$, we obtain $G_{\mu\nu}=8\pi G T_{\mu\nu}^{B}$, where $G_{\mu\nu}=R_{\mu\nu}-g_{\mu\nu}R/2$. Moreover, tracing the pure curvature terms gives $-\alpha R+2(3\beta+\gamma)\Box R$. The combination $3\beta+\gamma$ will also determine whether the conical geometry can be preserved. Before stepping further, we have to mention that we performed the tensor variations in \textit{Mathematica} with the \texttt{xAct} packages~\cite{xTensor,xCoba,xPerm,xPert,xTras}.

\subsection{Temporal and radial components of the vector equation}

We choose $r$ to be the areal radius, defined by the area $4\pi r^2$ of each sphere of symmetry. The static, spherically symmetric line element reads
\begin{equation}
 \dd s^2=-A(r)\dd t^2+\mathcal B(r)\dd r^2+
 r^2(\dd\theta^2+\sin^2\theta\,\dd\phi^2).
 \label{diagonal}
\end{equation}
Introducing $F=1/\mathcal B$ and the radial lapse factor $N=\sqrt{A\mathcal B}$, we write \eq{diagonal} and the most general one form sharing its symmetries as
\begin{equation}
 \dd s^2=-N^2(r)F(r)\dd t^2+\frac{\dd r^2}{F(r)}+r^2\dd\Omega^2,\qquad
 B=T(r)\dd t+P(r)\dd r ,
 \label{ansatz}
\end{equation}
where $\dd\Omega^2=\dd\theta^2+\sin^2\theta\,\dd\phi^2$ is the metric of the unit sphere. In the static exterior, $A=N^2F$ with $N>0$ and $F>0$. We normalize $A(\infty)=1$ and prescribe $F(\infty)=k>0$, $T(\infty)=q$ and $X(\infty)=s$. In this viewpoint, $N(\infty)=1/\sqrt{k}$. At large proper radial distance $\rho$, the area of a sphere approaches $4\pi k\rho^2$, so $k$ measures the solid angle relative to its Euclidean value.

A prime denotes differentiation with respect to $r$. The radial, temporal and angular eigenvalues of the Ricci tensor, denoted by $R_r=R^r{}_r$, $R_t=R^t{}_t$ and $R_\Omega=R^\theta{}_\theta=R^\phi{}_\phi$, respectively, follow from \eq{ansatz}. Using \texttt{xCoba}, we obtain
\begin{align}
 R_r&=-\frac{F''}{2}-\frac{F'}{r}-\frac{FN''}{N}-\frac{3F'N'}{2N},\label{rr}\\
 R_t&=R_r-\frac{2FN'}{rN},\label{rt}\\
 R_\Omega&=\frac{1-F-rF'}{r^2}-\frac{FN'}{rN}.\label{ro}
\end{align}
In particular, $R=R_t+R_r+2R_\Omega$ and $\sq=R_{\mu\nu}R^{\mu\nu}=R_t^2+R_r^2+2R_\Omega^2$. The only independent component of the field strength is $B_{rt}=T'$. From $\sqrt{-g}=Nr^2\sin\theta$ and $B^{rt}=-T'/N^2$, we obtain $\nabla_\mu B^{\mu t}=-(r^2T'/N)'/(Nr^2)$ and $\nabla_\mu B^{\mu r}=0$. The latter equality follows from stationarity. Thereby, the radial component of \eq{beq} is
\begin{equation}
 B^r\left[\lambda(X-s)-2U\right]=0,\qquad U=x R_r+yR .
 \label{radial}
\end{equation}
We consider intervals where $B^r=FP$ is nonzero, and extend the result by continuity at isolated zeros whenever the field is smooth. It follows from \eq{radial} that
\begin{equation}
 X=s+\frac{2}{\lambda}(xR_r+yR).
 \label{norm}
\end{equation}
By \eq{norm}, the local curvature determines how far the norm departs from $s$. For the temporal component, \eq{beq} gives
\begin{equation}
 \frac{1}{Nr^2}\left(\frac{r^2T'}{N}\right)'
 =\frac{T}{A}\left[\lambda(X-s)-2xR_t-2yR\right].
 \label{timebefore}
\end{equation}
By \eq{norm}, the bracket in \eq{timebefore} reduces to $2x(R_r-R_t)$. The coupling to $R$ cancels explicitly. Inserting \eq{rt} and using $A=N^2F$, we obtain
\begin{equation}
 \left(\frac{r^2T'}{N}\right)'=\frac{4xrTN'}{N^2}.
 \label{time}
\end{equation}
For $xT\ne0$, a closed one form requires a constant $N$ by \eq{time}. The purely temporal case $P\equiv0$ lies outside this reduction since \eq{radial} holds identically.

\subsection{The radial action and the independent metric equations}

The definition $X=FP^2-T^2/A$ allows us to trade $P$ for $X$ locally. By \eq{rt}, $B^\mu B^\nu R_{\mu\nu}=XR_r+2T^2N'/(rN^3)$. The part of the Lagrangian that depends on the auxiliary variable $X$ can be rearranged as
\begin{equation}
 XU-\frac{\lambda}{4}(X-s)^2
 =sU+\frac{U^2}{\lambda}-\frac{\lambda}{4}\left(X-s-\frac{2U}{\lambda}\right)^2 .
 \label{complete}
\end{equation}
The last square and its first variation vanish on \eq{norm}. In this manner, \eq{complete} provides an exact elimination of the radial vector component, including its effect on the metric variation. The term $U^2/\lambda$ remains even in a region without ordinary matter.

For convenience, define $a=\alpha+ys$ and $W=a+xs$. After integrating over the angles and discarding radial total derivatives, the action is $S=4\pi\int\dd t\,\dd r\,(\cL_0+\cL_1)$, where
\begin{align}
 \cL_0&=2aN(1-F-rF')+2xr\left(sF+\frac{T^2}{N^2}\right)N'+\frac{r^2T'^2}{2N},\label{lzero}\\
 \cL_1&=Nr^2\left[\beta R^2+\gamma\sq+\frac{(xR_r+yR)^2}{\lambda}\right].\label{lone}
\end{align}
To follow the integration by parts, define $\mathcal J_r=r^2(FN'+NF'/2)$. Equations~\eqref{rr}--\eqref{ro} imply
\begin{equation}
\begin{aligned}
Nr^2R_r&=2rFN'-\mathcal J_r',\\
Nr^2R&=2N(1-F-rF')-2\mathcal J_r' .
\end{aligned}
\label{boundary}
\end{equation}
Inserting \eq{boundary} into $Nr^2(aR+xsR_r)$ and removing the total derivative $-(2a+xs)\mathcal J_r'$ gives the first two geometric contributions in \eq{lzero}. The remaining terms follow from $B_t=T$ and $B_{\mu\nu}B^{\mu\nu}=-2T'^2/N^2$. Since \eq{lone} contains no explicit $T$, only $\cL_0$ contributes to the temporal vector equation.

Let us consider that  $\cE_Z[L]=\partial L/\partial Z-(\partial L/\partial Z')'+(\partial L/\partial Z'')''$ denote the Euler derivative with respect to a radial function $Z$. Varying $F$ and $N$ separately before fixing either function gives
\begin{align}
0&=2rW N'+\cE_F[\cL_1],\label{feq}\\
0&=2a-2W(F+rF')-\frac{2x}{N^2}(T^2+2rTT')-\frac{r^2T'^2}{2N^2}+\cE_N[\cL_1].\label{neq}
\end{align}
Varying $T$ gives \eq{time}. Appendix~\ref{app:radial} displays the two Euler derivatives in Eqs.~\eqref{feq} and~\eqref{neq}, including the fourth derivatives of the metric. Imposing $N'=0$ in the action would remove one of these equations.

How do the two radial variations determine all the components of the metric equation? Let $\mathfrak E_{\mu\nu}$ denote the left hand side of \eq{metriceq} minus its right hand side and put $\cL=\cL_0+\cL_1$. Once the radial vector equation holds, the implicit variation of $P$ contributes nothing. Since $g^{tt}=-1/(N^2F)$ and $g^{rr}=F$, the chain rule gives
\begin{equation}
\begin{aligned}
\cE_N[\cL]&=-2r^2\mathfrak E^t{}_t,\\
\cE_F[\cL]&=\frac{Nr^2}{F}\left(\mathfrak E^r{}_r-\mathfrak E^t{}_t\right).
\end{aligned}
\label{chain}
\end{equation}
See that Eqs.~\eqref{feq} and~\eqref{neq} imply both diagonal equations in \eq{chain}. To recover the mixed equation, initially replace $\dd t$ by $\dd t+\omega_r(r)\dd r$ in the metric and the one form. This transformation is a local change of time. Varying $\omega_r$ at fixed coordinate components of the vector gives a term proportional to the radial vector equation, so $\mathfrak E_{tr}=0$ on \eq{norm}.

For the angular component, the radial identity following from diffeomorphism invariance reduces on \eq{norm} to
\begin{equation}
(\mathfrak E^r{}_r)'+\frac{A'}{2A}(\mathfrak E^r{}_r-\mathfrak E^t{}_t)
+\frac{2}{r}(\mathfrak E^r{}_r-\mathfrak E^\theta{}_\theta)
=-\frac{T'}{2Nr^2}\cE_T[\cL].
\label{angularid}
\end{equation}
It is important to mention that the right hand side vanishes by \eq{time}, and \eq{angularid} gives $\mathfrak E^\theta{}_\theta=\mathfrak E^\phi{}_\phi=0$. We highlight here that the radial system determines all components of the field equations on the open exterior.

\section{Exact black holes at the minimum of the potential}\label{exact}

\subsection{Regularity of the bumblebee field}

We introduce an advanced coordinate $v$ through $\dd v=\dd t+\dd r/(NF)$. The metric becomes $\dd s^2=-A\dd v^2+2N\dd v\,\dd r+r^2\dd\Omega^2$. Solving $X=FP^2-T^2/A$ for $P$ yields $P=\pm\sqrt{T^2+AX}/(NF)$. We choose $T>0$ near the horizon, which is possible by the symmetry $B\mapsto-B$ whenever $T$ does not vanish there. The positive sign gives
\begin{equation}
B=T\dd v+\frac{NX}{T+\sqrt{T^2+AX}}\dd r .
\label{regularB}
\end{equation}
In obtaining \eq{regularB}, we rationalized $\sqrt{T^2+AX}-T$ to cancel the factor $1/F$ before taking the horizon limit. For a common simple zero of $A$ and $F$ at $r=\rh$, the coefficient of $\dd r$ in \eq{regularB} tends to $N(\rh)X(\rh)/[2T(\rh)]$. Here, a finite, nonzero value of $T$ allows a smooth extension across the future horizon, provided $N$ and $X$ are smooth there.

In advanced coordinates, write $B=T\dd v+J_r\dd r$, where $J_r$ denotes the radial component in this chart. Its norm is $X=2TJ_r/N+FJ_r^2$. If $T(\rh)=0$ and $J_r$ remains finite, one must have $X(\rh)=0$. A purely radial field of fixed positive norm, $B=\sqrt{s/F}\,\dd r$, therefore fails this regularity condition. For a purely temporal field with fixed negative norm, $T^2=-s A$ and the advanced radial component is $-T/(NF)$, which also diverges. Furthermore, it is importanto to emphasize that a regular timelike field of fixed norm must have a radial component near the horizon.

\subsection{What follows from the vector equation alone?}

We first impose $X=s$ and $\dd B=0$, so that $T=q$ is constant. Let $xq\ne0$ and assume that $B^r$ is nonzero throughout the connected exterior, apart from possible isolated smooth zeros. It follows from \eq{time} that $N$ is constant. In this case, $R_t=R_r$, and \eq{radial} becomes $(x+2y)R_r+2yR_\Omega=0$. Defining $Z=(1-F-rF')/r^2$, we find $R_\Omega=Z$ and $R_r=Z+rZ'/2$. Therefore,
\begin{equation}
(x+2y)rZ'+2(x+4y)Z=0 .
\label{zeq}
\end{equation}
If $x+2y=0$, \eq{zeq} implies $Z=0$. Otherwise, $Z=C_Zr^{-\nu}$, where $\nu=2(x+4y)/(x+2y)$ and $C_Z$ is an integration constant. Integrating $(rF)'=1-r^2Z$ gives
\begin{equation}
F=1-\frac{\mu}{r}-
\begin{cases}
C_Z r^{2-\nu}/(3-\nu),&\nu\ne3,\\[2pt]
C_Z\ln(r/r_0)/r,&\nu=3 ,
\end{cases}
\label{Fgeneral}
\end{equation}
where $\mu$ is a length and $r_0>0$ fixes the origin of the logarithm. The exponent $\nu-2=4y/(x+2y)$ in \eq{Fgeneral} also occurs in the extended theory with two derivatives~\cite{ZhuExtended}. In the notation of the present work, the power law solutions VI and VII of that reference have $W=0$. This exceptional choice removes the term proportional to $(rF)'$ in \eq{neq}.

Suppose $W\ne0$ and $F$ approaches a positive finite constant at infinity. For $\nu<2$ the boundary condition requires $C_Z=0$. For $\nu>2$, $F\to1$ and $N=1$. On a configuration satisfying $U=0$ everywhere the Euler derivatives of $U^2$ vanish. The terms in $\cE_N[\cL_1]$ from the remaining curvature squares are $O(r^{-\nu})$ or smaller, since each contains two additional derivatives of the Ricci tensor or two powers of the curvature, with a radial measure $r^2$. Inserting \eq{Fgeneral} into \eq{neq} gives
\begin{equation}
-2x(s+q^2)+2W C_Z r^{2-\nu}+O(r^{-\nu})=0 .
\label{leading}
\end{equation}
The constant and the next leading coefficient in \eq{leading} vanish separately. It follows that $s=-q^2$ and $C_Z=0$. The logarithmic solution obeys the same restriction since $1-F-rF'=C_Z/r$ for $\nu=3$. The remaining possibility $\nu=2$ corresponds to $y=0$ and a conical exterior. We now solve the metric equations for both possibilities.

\subsection{Schwarzschild geometry with a timelike VEV}

Let $h=2M>0$, where the mass parameter $M$ is defined by $A(r)=1-2M/r+o(r^{-1})$ at infinity. We write $f(r)=1-2M/r$. For $s=-b^2$ and $q=b>0$, the asymptotically flat solution obtained above takes the form
\begin{equation}
\dd s^2=-\left(1-\frac{2M}{r}\right)\dd t^2+
\frac{\dd r^2}{1-2M/r}+r^2\dd\Omega^2,
\label{schmetric}
\end{equation}
\begin{equation}
B=b\left(\dd t+\frac{\sqrt{2M/r}}{1-2M/r}\,\dd r\right).
\label{schbee}
\end{equation}
Indeed, $X=-b^2/f+fP^2=-b^2$ determines the magnitude of $P$ in \eq{schbee}. Its sign follows from \eq{regularB}. In advanced coordinates, \eq{schmetric} becomes $\dd s^2=-f\dd v^2+2\dd v\,\dd r+r^2\dd\Omega^2$ and $B=b[\dd v-\dd r/(1+\sqrt{2M/r})]$. Then, the radial coefficient at the future horizon is $-b/2$.

This is the timelike solution of Refs.~\cite{ZhuVEVs,ZhuExtended}. Its extension to \eq{action} is exact for arbitrary $\beta$, $\gamma$ and $y$. The Ricci tensor vanishes, and so do both quadratic contributions to \eq{metriceq}. The condition $s=-q^2$ is still essential for $x\ne0$, since varying $B^\mu B^\nu R_{\mu\nu}$ produces derivatives of $B^\mu B^\nu$ even when $R_{\mu\nu}=0$.

It is instructive to keep the metric in \eq{schmetric} and relax the condition $\dd B=0$. Equation~\eqref{time} now integrates to $T=q+Q/r$, where $Q$ is the dimensionless Coulomb amplitude of the bumblebee field. Since $T^2+2rTT'=q^2-Q^2/r^2$, \eq{neq} becomes
\begin{equation}
-2x(s+q^2)+\left(2x-\frac12\right)\frac{Q^2}{r^2}=0 .
\label{stealtheq}
\end{equation}
For $Q\ne0$, \eq{stealtheq} requires $x=1/4$ and $s=-q^2$. A second field on the same Schwarzschild geometry is
\begin{equation}
B=\left(q+\frac{Q}{r}\right)\dd t+
\frac{\sqrt{2q(Q+Mq)/r+Q^2/r^2}}{1-2M/r}\,\dd r .
\label{stealthB}
\end{equation}
For $q>0$ and $Q>0$, \eq{regularB} gives a smooth field at the future horizon. In the limit $q=0$, the null field $B=(Q/r)\dd v$ tends to zero at infinity and differs from a nonzero null VEV. In contrast to \eq{schbee}, the invariant $B_{\mu\nu}B^{\mu\nu}$ in \eq{stealthB} equals $-2Q^2/r^4$. At $x=1/4$ and $y=-1/8$, the nonminimal interaction reduces to $G_{\mu\nu}B^\mu B^\nu/4$. Chagoya \textit{et al.}~\cite{Chagoya2016} obtained Eqs.~\eqref{schmetric} and~\eqref{stealthB} for this interaction in the absence of a potential and curvature squares. In the bumblebee theory~\cite{ZhuVEVs,ZhuExtended}, both the potential and its first derivative vanish on this profile. Moreover, $X$ is constant and the metric is Ricci flat. Remarkably, the same solution therefore holds for arbitrary $y$, $\beta$ and $\gamma$. It is important to mention that geodesics and minimally coupled test fields on \eq{schmetric} cannot distinguish these two vector profiles.

For comparison, if $x=0$ and $y\ne0$, \eq{beq} for a nonzero closed field at the minimum requires only $R=0$. Equation~\eqref{metriceq} reduces to the vacuum metric equation of $aR+\gamma R_{\mu\nu}R^{\mu\nu}$ evaluated at $R=0$. Then, the scalar flat spherical black holes studied in Refs.~\cite{Lu2015a,Lu2015b} admit a local embedding with $T=q$ and $X=s$ wherever $q^2+sA>0$. Their metric need not have constant $N$. The term proportional to $x$ in \eq{time} explains why this construction does not carry over to a general nonzero coupling.

\subsection{When does the conical geometry survive?}

Let us first determine the metric compatible with a Coulomb profile $T=q+Q/r$ at $X=s$. We assume $xq\ne0$ and a nonvanishing radial field as above. Since $r^2T'=-Q$, multiplying \eq{time} by $N^2$ gives
\begin{equation}
[Q-4x(qr+Q)]N'=0 .
\label{coulomblapse}
\end{equation}
The coefficient of $N'$ in \eq{coulomblapse} has at most one zero. By continuity, $N$ is constant throughout the exterior. Here, \eq{zeq} still holds. If $F$ approaches $k>0$ with $k\ne1$, the only term in \eq{Fgeneral} that can change the constant at infinity has $\nu=2$. This fixes $y=0$ and gives $F=k-\mu/r$. Normalizing $A=N^2F$ at infinity and fixing its mass term yield $N=1/\sqrt{k}$ and $\mu=kh$. In this manner, the two vector equations determine the radial dependence of the metric.

In contrast, on $F=kf$ and $N=1/\sqrt{k}$, \eq{time} integrates to $T=q+Q/r$ even when $q=0$. We write $D=1-k$ for the fractional solid angle deficit, which can be negative. Equations~\eqref{rr}--\eqref{ro} give $R_t=R_r=0$, $R_\Omega=D/r^2$ and $R=2D/r^2$. In this manner, $X=s$ requires $yD=0$ wherever the radial component is nonzero.

The Euler derivative in \eq{feq} must be evaluated before substituting the conical metric. This gives
\begin{equation}
0=-\frac{8D}{\sqrt{k}\,r^2}(3\beta+\gamma) .
\label{obstruct}
\end{equation}
For $D\ne0$, \eq{obstruct} sets $\gamma=-3\beta$. At this value of the couplings, \eq{neq} reduces exactly to
\begin{equation}
0=2\{\alpha-k[\alpha+x(s+q^2)]\}
+\frac{k(2x-\tfrac12)Q^2-2\beta(1-k^2)}{r^2} .
\label{balance}
\end{equation}
The terms linear in $Q$ cancel in \eq{balance} for the same reason as in \eq{stealtheq}. For a closed field, $Q=0$. Since $k>0$ and $k\ne1$, the coefficient of $1/r^2$  needs that $\beta=0$ and, by \eq{obstruct}, $\gamma=0$. Even the cancellation $3\beta+\gamma=0$ is insufficient to preserve the closed conical solution.

For comparison, in the limit $\beta=\gamma=y=Q=0$ one recovers $k^{-1}=1+x(s+q^2)/\alpha$. With $q=0$ and $s=b^2>0$, the conventional parameter of Ref.~\cite{Casana} is $\ell_{\mathrm C}=xb^2/\alpha$ and $g_{rr}=(1+\ell_{\mathrm C})/f$. The purely radial one form nevertheless remains singular at the future horizon. Together with \eq{leading}, the result proves that, for $xqW\ne0$ and at least one nonzero curvature squared coefficient, the only black hole in this closed sector with $X=s$ and the stated asymptotics is the positive mass Schwarzschild solution with its timelike configuration, up to the choice of the regular sign. At this point, no such uniqueness is inferred for $x=0$, $W=0$, $B^r\equiv0$ or a varying norm.

\subsection{An exact conical black hole with nonzero field strength}

For $Q\ne0$ the second term of \eq{balance} admits a different cancellation. Let $y=0$, $\gamma=-3\beta$, $x\ne1/4$ and $\alpha\ne0$. The solution in static coordinates is
\begin{equation}
\dd s^2=-\left(1-\frac{2M}{r}\right)\dd t^2+
\frac{1+x(s+q^2)/\alpha}{1-2M/r}\,\dd r^2+r^2\dd\Omega^2 ,
\label{conemetric}
\end{equation}
\begin{equation}
B=\left(q+\frac{Q}{r}\right)\dd t+
\frac{\sqrt{(q+Q/r)^2+s(1-2M/r)}}{\sqrt{k}(1-2M/r)}\,\dd r ,
\label{conebee}
\end{equation}
where the two constants satisfy
\begin{equation}
k=\frac{\alpha}{\alpha+x(s+q^2)},\qquad
Q^2=\frac{4\beta(1-k^2)}{k(4x-1)} .
\label{conecouplings}
\end{equation}
The sign displayed in \eq{conebee} is regular at the future horizon for $q+Q/h>0$. In fact, in advanced coordinates it takes the form
\begin{equation}
B=\left(q+\frac{Q}{r}\right)\dd v+
\frac{s\,\dd r}{\sqrt{k}\left[q+Q/r+\sqrt{(q+Q/r)^2+s(1-2M/r)}\right]} .
\label{conereg}
\end{equation}
Equations~\eqref{conemetric}--\eqref{conereg} solve the classical equations for any $\lambda>0$. The geometry requires $k>0$ and the right hand side for $Q^2$ in \eq{conecouplings} must be positive for this solution. We require a strictly positive radicand and a nonzero denominator in \eq{conereg} at finite $r\ge h$. At a zero of the radicand, differentiability of the one form may require a change of sign of the square root. For $s=0$, one may directly use $B=(q+Q/r)\dd v$. A sufficient choice for all three vacua is $q>0$, $Q>0$ and $q^2+s\ge0$. Indeed, for $s<0$, $sf\ge s$ outside the horizon. For $s\ge0$, both terms in the radicand are nonnegative.

As an explicit example, take $\alpha M^2=1$, $x=1/2$, $\beta=1/18$ and $k=4/5$. Equation~\eqref{conecouplings} fixes $Q^2=1/10$ and $(s+q^2)M^2=1/2$. The three choices $sM^2=-1/4,0,1/4$ correspond to $q^2M^2=3/4,1/2,1/4$, respectively. All three fields are regular on the future horizon for the positive root of $Q^2$. Their invariant field strength is $B_{\mu\nu}B^{\mu\nu}=-2kQ^2/r^4$. At fixed metric and $Q^2$, the three choices of the potential admit distinct asymptotic causal characters, even in the presence of curvature squared terms.

In Appendix~\ref{app:fixed} we derive Eqs.~\eqref{conemetric} and~\eqref{conebee} without assuming a Coulomb profile. All three examples satisfy the analyticity and nondegeneracy conditions used there.

For $\gamma=-3\beta$, in four dimensions, the curvature squared contribution $\beta(R^2-3\sq)$ is $-3\beta/2$ times the difference between the square of the Weyl tensor and the Euler density. To compare with conformal gravity~\cite{Riegert1984,Mannheim1991,LiConformal2013}, put $\tau=t/\sqrt{k}$ in \eq{conemetric}. The metric function $-g_{\tau\tau}=1/g_{rr}$ is $k-kh/r$. In the spherical solution of Ref.~\cite{LiConformal2013}, setting the linear and cosmological terms to zero gives the same radial dependence, with $k^2-1=Q_{\rm em}^2$ in the normalization of its Maxwell charge $Q_{\rm em}$. A real charge has to follwo $k\ge1$. In contrast, \eq{conecouplings} gives $k^2-1=k(1-4x)Q^2/(4\beta)$ for $\beta\ne0$. The difference $k^2-1$ can now be negative, as in our examples. The Einstein term and the VEV fix the solid angle, and the same vector supplies the field strength required by \eq{balance}. When $x=1/4$, the $Q^2$ contribution vanishes, recovering the exceptional freedom of the theory with two derivatives if $\beta=\gamma=0$~\cite{ZhuVEVs,LiuVEVs,AABorn26}.

\section{Black holes with a varying bumblebee norm}\label{deform}

\subsection{Boundary conditions and integration of the equations}

Let us now allow $X$ and $T$ to vary at finite $r$. We prescribe $X(\infty)=s$ and $T(\infty)=q$. To isolate the field strength induced by curvature, we now exclude the $1/r$ term present in the temporal component of \eq{conebee}.

We introduce a dimensionless parameter $\ep$ multiplying $\cL_1$. Equivalently, we scale $\beta$, $\gamma$ and $\lambda^{-1}$ by $\ep$ after eliminating $X$. The physical values are restored at $\ep=1$. We construct a formal expansion in nonnegative powers of $\ep$ at fixed $M$, $q$ and asymptotic time normalization. This procedure takes into account the solution continuously connected to the equations with two derivatives~\cite{Simon1990,ParkerSimon1993}. In particular, it does not exhaust the independent massive solutions of a fourth order boundary value problem~\cite{Lu2015b,Lu2017}. Moreover, the limit $\lambda\to\infty$ allows $\lambda(X-s)$ to remain finite. It is different from imposing $V'(s)=0$ throughout the exterior at finite $\lambda$.

At zeroth order, \eq{feq} gives $N_0'=0$ for $W\ne0$. By \eq{time}, $T_0=q$ after removing the Coulomb term. The remaining equation integrates to $W(rF_0)'=a-xkq^2$. Imposing $F_0(\infty)=k$ fixes the integration constants apart from the mass,
\begin{equation}
 A_0=1-\frac{h}{r},\qquad F_0=k A_0,\qquad
 k=\frac{a}{W+xq^2},\qquad N_0=k^{-1/2}.
 \label{seed}
\end{equation}
We assume that $a$, $W$ and $W+xq^2$ are nonzero and $k>0$. In particular, for $x\ne0$ the asymptotic temporal component has to satisfy $q^2=a(k^{-1}-1)/x-s$. The leading radial component in an asymptotic orthonormal frame has squared magnitude $q^2+s$. A nonzero radial component points along different spatial directions on a large sphere. A spacelike VEV in this calculation is radial at infinity, and a homogeneous spatial vector would lie outside the spherical ansatz. We require $q>0$ and $q^2+s>0$ for the mixed solutions considered below. The limiting case $q^2+s=0$ in \eq{seed} gives $k=1$.

We expand $N=k^{-1/2}(1+\ep n_1+\cdots)$, $T=q(1+\ep t_1+\cdots)$ and $F=F_0+\ep F_1+\cdots$, where the corrections are functions of $r$. At first order the Euler derivatives of $\cL_1$ are evaluated on \eq{seed}. To write them compactly, define
\begin{equation}
 P_0=\beta+\frac{y^2}{\lambda},\qquad
 J=\frac{xy}{\lambda},\qquad H=6P_0+2\gamma+J,\qquad
 L_0=(2P_0+\gamma)D-2(4P_0+\gamma)k .
 \label{combinations}
\end{equation}
In particular, $P_0$ is the coefficient of $R^2$ after the elimination in \eq{complete}. The term proportional to $x^2R_r^2/\lambda$ has zero first variation on the leading metric because $R_r=0$ there. The cross term $2J R_rR$ still contributes. Direct differentiation of \eq{lone} yields
\begin{align}
 \left.\sqrt{k}\,\cE_F[\cL_1]\right|_0&=-\frac{4DH}{r^2},\label{sourcef}\\
\left.\cE_N[\cL_1]\right|_0&=\frac{2DL_0}{r^2}+\frac{4Dkh(H-2J)}{r^3} .\label{sourcen}
\end{align}
The vertical bar denotes evaluation on \eq{seed} after variation. Combining \eq{sourcef} with \eq{feq} gives $n_1'=2DH/(Wr^3)$. Defining $n=-DH/W$ and integrating once, we find $n_1=n/r^2+C_N$. The normalization of time fixes $C_N=0$.

At first order, \eq{time} reads $(r^2t_1')'=4xr n_1'=-8xn/r^2$. Integrating once gives $r^2t_1'=8xn/r+C_Q$, and one further integration yields $t_1=-4xn/r^2-C_Q/r+C_T$. A constant $C_T$ would change the prescribed value of $q$. Moreover, $C_Q$ would introduce a Coulomb amplitude unrelated to the curvature correction. Our boundary conditions set $C_T=C_Q=0$. In this manner, we obtain
\begin{equation}
 n_1=\frac{n}{r^2},\qquad t_1=-\frac{4xn}{r^2},\qquad
 n=-\frac{DH}{W}.
 \label{profiles1}
\end{equation}
Substituting \eq{profiles1} and \eq{sourcen} into \eq{neq} gives the equation for $F_1$,
\begin{equation}
 W(rF_1)'=\frac{DL_0+2xkq^2(1-4x)n}{r^2}
 +\frac{2Dkh(H-2J)}{r^3}.
 \label{Fint}
\end{equation}
To integrate \eq{Fint}, let $c_2$ and $c_3$ be the coefficients of $r^{-2}$ and $r^{-3}$ on its right hand side. It follows that $WrF_1=C_M-c_2/r-c_3/(2r^2)$. The term $C_M/(Wr)$ would shift the mass parameter since the correction to $N$ starts at order $r^{-2}$. Setting $C_M=0$ gives
\begin{equation}
 F_1=-\frac{DL_0+2xkq^2(1-4x)n}{Wr^2}
 -\frac{Dkh(H-2J)}{Wr^3}.
 \label{Fone}
\end{equation}
Since $A=N^2F$, both $F_1$ and $n_1$ contribute to $A=A_0+\ep A_1+O(\ep^2)$. Equations~\eqref{Fone} and~\eqref{profiles1} give $A_1=F_1/k+2A_0 n_1$.

\subsection{Explicit line element and one form}

Besides $n$ in \eq{profiles1}, two coefficients of dimension length squared enter the solution,
\begin{align}
 p&=-\frac{D}{W}\left[\left(1+\frac1k\right)(2P_0+\gamma)+2J\right]
 -\frac{2xq^2(1-4x)}{W}\,n,\label{pp}\\
 u&=\frac{D}{W}(H+2J).\label{uu}
\end{align}
For the couplings defined in Eqs.~\eqref{action} and~\eqref{combinations}, the black hole exterior through first order is
\begin{equation}
 \begin{aligned}
 \dd s^2={}&-\left[1-\frac{2M}{r}+\ep\left(\frac{p}{r^2}+\frac{2Mu}{r^3}\right)\right]\dd t^2 +\frac{(1+\ep n/r^2)^2}{k\left[1-2M/r+\ep(p/r^2+2Mu/r^3)\right]}\,\dd r^2+r^2\dd\Omega^2 .
 \end{aligned}
 \label{newmetric}
\end{equation}
The ratio in \eq{newmetric} keeps the zero of $A$ and the pole of $g_{rr}$ at the same radius. To write the bumblebee field in the same spherical coordinates, set $A_\ep=1-2M/r+\ep(p/r^2+2Mu/r^3)$, $N_\ep=(1+\ep n/r^2)/\sqrt{k}$, $T_\ep=q(1-4\ep xn/r^2)$ and $X_\ep=s+4\ep yD/(\lambda r^2)$. The last expression follows by inserting \eq{seed} into \eq{norm} after the scaling of $\lambda^{-1}$. Solving for $P$, it gives
\begin{equation}
 B=T_\ep\dd t+\frac{N_\ep}{A_\ep}\sqrt{T_\ep^2+A_\ep X_\ep}\,\dd r .
 \label{staticB}
\end{equation}
To extend Eqs.~\eqref{newmetric} and~\eqref{staticB} across the future horizon, we introduce $\dd v=\dd t+(N_\ep/A_\ep)\dd r$. The metric becomes
\begin{equation}
 \dd s^2=-\left[1-\frac{2M}{r}+\ep\left(\frac{p}{r^2}+\frac{2Mu}{r^3}\right)\right]\dd v^2
 +\frac{2}{\sqrt{k}}\left(1+\frac{\ep n}{r^2}\right)\dd v\,\dd r+r^2\dd\Omega^2+O(\ep^2).
 \label{newadvanced}
\end{equation}
The corresponding one form follows from \eq{regularB},
\begin{equation}
 B=q\left(1-\frac{4\ep xn}{r^2}\right)\dd v+
 \frac{(1+\ep n/r^2)[s+4\ep yD/(\lambda r^2)]}
 {\sqrt{k}\left(T_\ep+\sqrt{T_\ep^2+A_\ep X_\ep}\right)}\,\dd r+O(\ep^2).
 \label{newB}
\end{equation}
Equations~\eqref{newadvanced} and~\eqref{newB} distinguish the roles of the two nonminimal couplings. The first correction to the norm is proportional to $y$, whereas the induced field strength $B_{rt}=8\ep xqn/r^3+O(\ep^2)$ requires $x\ne0$. The latter falls off as $r^{-3}$, one power faster than the Coulomb field in \eq{conebee}. When $y=0$, the norm can first change at second order, even though $A$ and $T$ can change at first order.

It is important to mention that the potential enters the original equations through $\lambda(X-s)/\ep$. Accordingly, the second order term of $X$ contributes to the first order metric equations. By eliminating $X$ through \eq{complete}, it incorporates this contribution directly. Appendix~\ref{second} gives its explicit form.

\subsection{Timelike, null and spacelike vacua at the same solid angle}

To compare the three vacua at fixed $M$ and $k$, we adjust $q$ for each choice of $s$ in the potential. Defining $\eta=(k^{-1}-1)/x$ for $x\ne0$, we obtain the asymptotic data in Table~\ref{tab:vev} from \eq{seed}.
\begin{table}[tbp]
\centering
\caption{Asymptotic data for the three vacua at a fixed solid angle. The last column gives the leading squared radial component in an orthonormal frame.}
\label{tab:vev}
\begin{tabular*}{.95\linewidth}{@{\extracolsep{\fill}}lcccc}
\toprule
Vacuum & $s$ & $W$ & $q^2$ & $q^2+s$\\
\midrule
Timelike & $-b^2$ & $\alpha-(x+y)b^2$ & $(\alpha-yb^2)\eta+b^2$ & $(\alpha-yb^2)\eta$\\
Null & $0$ & $\alpha$ & $\alpha\eta$ & $\alpha\eta$\\
Spacelike & $b^2$ & $\alpha+(x+y)b^2$ & $(\alpha+yb^2)\eta-b^2$ & $(\alpha+yb^2)\eta$\\
\bottomrule
\end{tabular*}
\end{table}

For $x+y\ne0$, the coefficient of $r^{-3}$ in $A$ depends on $s$ through $W=\alpha+(x+y)s$. Nevertheless, for $D(H+2J)\ne0$, Eqs.~\eqref{profiles1} and~\eqref{uu} give $n/u=-H/(H+2J)$, independently of $s$ and $q$. If $x+y=0$, the dependence on $s$ through $W$ disappears, but the last term of \eq{pp} can still depend on $s$ through $q^2$. Alsoo, the relative size of the three corrections depends on the couplings as well as on the causal character of the VEV.

For the numerical comparison, we choose
\begin{equation}
 \alpha M^2=1,\quad x=0.2,\quad y=0.1,\quad
 \beta=0.04,\quad\gamma=-0.06,\quad\lambda=20,\quad k=0.8 .
 \label{numbers}
\end{equation}
We use $sM^2=-1/2,0,1/2$ in this order, so that $q^2M^2=27/16,5/4,13/16$. The relatively large deficit in \eq{numbers} makes the separation of the profiles visible in \fig{profileFig}. It exceeds the conditional precession bound in Sec.~\ref{bounds}. The examples refer to a fixed mass parameter, since varying $M$ at fixed dimensional couplings changes $\alpha M^2$, $sM^2$ and $q^2M^2$.

\pair{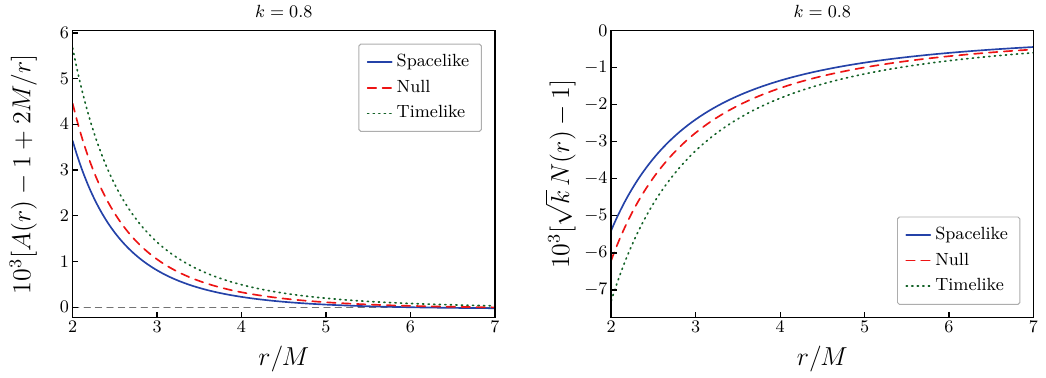}{First order changes of the redshift function on the left and of the normalized radial lapse factor on the right. The three configurations have the same mass parameter and asymptotic solid angle.}{profileFig}

For direct comparison, let $v_r=M/r$, set $\ep=1$ and maintain the first order functions. In the spherical coordinates of \eq{diagonal}, the three line elementts can be written as
\begin{equation}
 \dd s_i^2=-A_i(r)\dd t^2+\frac{5\mathcal N_i^2(r)}{4A_i(r)}\dd r^2+r^2\dd\Omega^2 ,
 \label{metrics3}
\end{equation}
where $i$ labels the asymptotic vacuum and $\mathcal N_i=\sqrt{k}N_i$. For the data in \eq{numbers}, the functions entering \eq{metrics3} are
\begin{equation}
 \begin{aligned}
 A_{\rm time}&=1-2v_r-0.00695433v_r^2+0.05929412v_r^3,\\
 \mathcal N_{\rm time}&=1-0.02917647v_r^2,\\[2pt]
 A_{\rm null}&=1-2v_r-0.00737000v_r^2+0.05040000v_r^3,\\
 \mathcal N_{\rm null}&=1-0.02480000v_r^2,\\[2pt]
 A_{\rm space}&=1-2v_r-0.00734631v_r^2+0.04382609v_r^3,\\
 \mathcal N_{\rm space}&=1-0.02156522v_r^2 .
 \end{aligned}
 \label{threeprofiles}
\end{equation}
The coefficients in \eq{threeprofiles} are rounded only for display. Each field is given by \eq{staticB} with the corresponding $q$ and $s$. The positive cubic term in the left panel of \fig{profileFig} dominates near the horizon. The total correction changes sign at $r/M=-2u/p$, approximately $8.53$, $6.84$ and $5.97$, respectively. The first of these zeros lies beyond the plotted interval. In the right panel, all three radial lapse corrections approach zero from below. Their separation measures the change of $1/W$ at fixed $k$.

It is worth pointing out that the asymptotically null field in \eq{numbers} is spacelike at finite $r$ to first order, since $X_\ep=4\ep yD/(\lambda r^2)>0$ for $\ep>0$. In contrast,, the exact field in \eq{conereg} with $s=0$ remains null at every radius.

\subsection{Higher orders}

The calculation can be continued without prescribing the radial dependence of the corrections. Let $\bar N=\sqrt{k}N$, $\bar T=T/q$ and $\bar{\cL}=\sqrt{k}(\cL_0+\ep\cL_1)$. Denote the coefficients of $\ep^m$ in $\bar N$, $\bar T$ and $F$ by $n_m$, $t_m$ and $F_m$, respectively. To obtain the sources at order $m\ge1$, insert the solution through order $m-1$ into $\cE_F[\bar{\cL}]$, $\cE_{\bar T}[\bar{\cL}]/(kq^2)$ and $\cE_{\bar N}[\bar{\cL}]$. Let $\mathcal U_m$, $\mathcal V_m$ and $\mathcal Y_m$ denote the coefficients of $\ep^m$ in these three expressions.

Since $\cL_1$ already carries a factor $\ep$, only $\cL_0$ acts on the unknown functions at this order. In particular, the first equation gives $2Wr n_m'=-\mathcal U_m$. Once $n_m$ is known, the second equation takes the form $(r^2t_m')'=\mathcal V_m+4xr n_m'$. Finally, the third equation determines $(rF_m)'$. Integrating successively, we obtain
\begin{align}
 n_m(r)&=\frac{1}{2W}\int_r^\infty\frac{\mathcal U_m(z)}{z}\,\dd z,\label{integraln}\\
 t_m(r)&=\int_r^\infty\left(\frac1r-\frac1z\right)
 [\mathcal V_m(z)+4xz n_m'(z)]\,\dd z,\label{integralt}\\
 F_m(r)&=-\frac{1}{2Wr}\int_r^\infty
 \left\{\mathcal Y_m(z)+4xkq^2[n_m(z)-t_m(z)-zt_m'(z)]\right\}\dd z .
 \label{integralf}
\end{align}
The upper limits in Eqs.~\eqref{integraln}--\eqref{integralf} fix the integration constants at each order. A constant in $n_m$ would change the time normalization. The two homogeneous solutions in \eq{integralt} would shift $q$ and the Coulomb amplitude, while a term proportional to $1/r$ in $F_m$ would shift $M$. In other words, these conditions leave terms nonanalytic in $\ep$ undetermined.

For example, at $m=1$ we have $\mathcal U_1=-4DH/r^2$, $\mathcal V_1=0$ and $\mathcal Y_1$ given by \eq{sourcen}. The first two integrals give \eq{profiles1}, and the last gives \eq{Fone}. More generally, let $U_j$, $V_j$ and $Y_j$ denote the coefficients of $r^{-j}$ in the three sources at a given order $m$. Let us consider that $n_j^{(m)}$, $t_j^{(m)}$ and $f_j^{(m)}$ denote the corresponding coefficients in $n_m$, $t_m$ and $F_m$. For $j\ge2$, Eqs.~\eqref{integraln}--\eqref{integralf} reduce to
\begin{align}
 n_j^{(m)}&=\frac{U_j}{2Wj},\label{recn}\\
 t_j^{(m)}&=\frac{V_j-4xj n_j^{(m)}}{j(j-1)},\label{rect}\\
 f_j^{(m)}&=-\frac{Y_j+4xkq^2[n_j^{(m)}+(j-1)t_j^{(m)}]}{2W(j-1)} .\label{recf}
\end{align}
To see the origin of the denominators in Eqs.~\eqref{recn}, \eqref{rect} and~\eqref{recf}, note that $r(\dd/\dd r)r^{-j}=-jr^{-j}$, whereas $(r^2(r^{-j})')'=j(j-1)r^{-j}$. At second order $\bar N$ and $\bar T$ acquire powers $j=4,5$, while $A$ and $F$ also have a term with $j=6$. Appendix~\ref{second} gives the explicit second order metric coefficients for the three configurations and the prescription used to compute the orbital corrections.

\section{Horizon and curvature}\label{horizons}

\subsection{The outer Killing horizon}

For a static spacetime, the norm of the Killing field $K^\mu=(\partial_t)^\mu$ is $-A$. The normal to a surface of constant $r$ has squared norm $F$. Therefore, a simple zero of $A$ at which $N$ is finite and nonvanishing defines a null Killing horizon. This can also be seen directly from \eq{newadvanced}. Outgoing radial light rays satisfy $\dd r/\dd v=A/(2N)$, whereas ingoing radial rays have $v$ constant. The outgoing velocity vanishes at the outer zero and changes sign across it.

In Eqs.~\eqref{schmetric} and~\eqref{conemetric} the horizon is located at $h=2M$. For the deformed solution, let $\rh=h+\ep r_1+O(\ep^2)$. Expanding $A(\rh)=0$ gives $A_0'(h)r_1+A_1(h)=0$. Since $A_0'(h)=1/h$, we obtain
\begin{equation}
 \rh=h-\ep\frac{p+u}{h}+O(\ep^2).
 \label{hor}
\end{equation}
Since $r$ is the areal radius, \eq{hor} gives $\mathcal A_{\mathrm H}=4\pi h^2-8\pi\ep(p+u)+O(\ep^2)$ for the horizon area. At fixed $M$, a positive $p+u$ decreases the area. For the parameters in \eq{numbers}, the decrease is largest for the timelike VEV.

For sufficiently small $|p|/h^2$, $|u|/h^2$ and $|n|/h^2$, the zero continuously connected to $h$ is simple. For instance, at first order $r^2 A_\ep'=h-2\ep p/r-3\ep uh/r^2$. To locate the outer horizon for the three vacua in \eq{numbers}, we set $\ep=1$ and keeps successively the first six orders of the expansion. At each order, clearing the radial denominators reduces the problem to counting real zeros of polynomials with rational coefficients.

We find $A'>0$ for $r/M\ge39/20$ and $A(39M/20)<0<A(2M)$. In this manner, each metric admits precisely one simple zero in this interval and no larger one. Furthermore, $N$, $T$ and $T^2+AX$ remain positive throughout this region, so the denominator in \eq{regularB} remains finite and nonzero at the horizon. The additional roots of $r^3 A_\ep$ at small $r$ lie outside the range of validity of the first order expansion. With the usual future continuation, the outer Killing horizon bounds the region from which light can escape. As it is straight forward to see, the causal boundary for other dynamical modes depends on their characteristic equations.

\subsection{Curvature invariants and surface gravity}

The Ricci scalar of the exact cone is $2D/r^2$. Although it has no dependence on $M$, the curvature associated with $M$ is present in the Kretschmann scalar $\mathcal K=R_{\mu\nu\rho\sigma}R^{\mu\nu\rho\sigma}$. Contracting the Riemann tensor of \eq{ansatz} gives
\begin{equation}
 \mathcal K=\left(F''+3F'\frac{N'}N+2F\frac{N''}N\right)^2+
 \frac{2}{r^2}\left[\left(F'+2F\frac{N'}N\right)^2+F'^2\right]
 +\frac{4(1-F)^2}{r^4} .
 \label{kre}
\end{equation}
Equation~\eqref{kre} contains no inverse powers of $F$. It is finite at a simple horizon with smooth $F$ and finite, smooth, nonzero $N$. For \eq{conemetric} the result is $\mathcal K=12k^2h^2/r^6+8khD/r^5+4D^2/r^4$. At $k=1$ this is $48M^2/r^6$, as expected. The curvature of the two exact metrics diverges at the center of their metric extensions. 

The surface gravity $\kappa_{\mathrm H}$ is defined by $K^\nu\nabla_\nu K^\mu=\kappa_{\mathrm H}K^\mu$ on the future horizon. With the chosen normalization, $\kappa_{\mathrm H}=A'(\rh)/[2N(\rh)]$. Using \eq{hor}, we find
\begin{equation}
 \kappa_{\mathrm H}=\frac{\sqrt{k}}{2h}\left[1-\ep\frac{u+n}{h^2}\right]+O(\ep^2)
 =\frac{\sqrt{k}}{2h}\left[1-\ep\frac{2Dxy}{\lambda W h^2}\right]+O(\ep^2).
 \label{surface}
\end{equation}
It turns out that the term proportional to $p$ in $A'$ cancels the part arising from the shift of the horizon. Furthermore, Eqs.~\eqref{profiles1} and~\eqref{uu} imply $u+n=2DJ/W$. The pure curvature squared coefficients cancel from the first correction to \eq{surface}, although they do change the area. For a minimally coupled relativistic field the corresponding Hawking temperature is $T_{\mathrm H}=\kappa_{\mathrm H}/(2\pi)$. The distinction between the area and the surface gravity is especially relevant in a theory with nonminimal curvature couplings~\cite{AnThermo,MaiThermo,AAevap25}.

For the timelike example at $\ep=1$, the first two fractional contributions to the temperature are $-1.1765\times10^{-4}$ and $1.0557\times10^{-4}$. These contributions nearly cancel, and the partial sum changes sign between fifth and sixth order (see Appendix~\ref{second} for further detaills). 

\section{Geodesics and the role of the vacuum}\label{orbits}

\subsection{Null geodesics and the shadow}

We consider particles minimally coupled to the metric and restrict the motion to the equatorial plane by spherical symmetry. A dot denotes a derivative with respect to an affine parameter for photons and proper time for massive particles. Let $E=A\dot t$ be the conserved energy and $L=r^2\dot\phi$ the conserved angular momentum, per unit rest mass for massive particles. The normalization $g_{\mu\nu}\dot x^\mu\dot x^\nu=-\sigma$ gives
\begin{equation}
 N^2\dot r^2+V_\sigma(r)=E^2,\qquad
 V_\sigma(r)=A(r)\left(\sigma+\frac{L^2}{r^2}\right),
 \label{radgeo}
\end{equation}
where $\sigma=0$ for light and $\sigma=1$ for a massive particle. This form of \eq{radgeo} separates the role of $A$ in locating a turning point from that of $N$ in determining the radial velocity.

For light, define the impact parameter $\mathfrak b=L/E>0$. The circular null orbit at $r=\rp$ is determined by the stationary value of $r^2/A$~\cite{Claudel2001,Perlick2022}. The orbit relevant for capture is a maximum of $A/r^2$, with
\begin{equation}
 \rp A'(\rp)=2A(\rp),\qquad \bc=\frac{\rp}{\sqrt{A(\rp)}} .
 \label{phcond}
\end{equation}
The constant $\bc$ is the critical value of $\mathfrak b$. For a static observer at $r_{\mathrm o}>\rp$, projection onto the local orthonormal frame gives the angular radius $\theta_{\mathrm{sh}}$ of the shadow through $\sin\theta_{\mathrm{sh}}=\bc\sqrt{A(r_{\mathrm o})}/r_{\mathrm o}$. The local angular relation does not require a Euclidean identification of the areal radius with the proper distance.

Both exact geometries give $\rp=3M$ and $\bc=3\sqrt3 M$. For the metric in \eq{newmetric}, the first expression in \eq{phcond} is equivalent to $-2+3h/r-4\ep p/r^2-5\ep uh/r^3=0$ at the orbit. Expanding around $3h/2$ gives
\begin{equation}
 \rp=\frac{3h}{2}-\ep\frac{2(6p+5u)}{9h}+O(\ep^2).
 \label{rph}
\end{equation}
As $r/\sqrt{A_0}$ is stationary at $3h/2$, the displacement of the orbit drops out of the first variation of $\bc$. We obtain
\begin{equation}
 \bc=\frac{3\sqrt3 h}{2}\left[1-\ep\frac{2(3p+2u)}{9h^2}\right]+O(\ep^2).
 \label{bcrit}
\end{equation}
Therefore, a change of the photon sphere in \eq{rph} need not produce a change of the shadow at the same order. In particular, $3p+2u=0$ leaves the critical impact parameter unchanged. Using the local planar impact parameter convention, the geometrical capture cross section is $\sigma_{\mathrm{cap}}=\pi\bc^2$~\cite{HeidariScatt24}. In a conical space an incident flux specified per unit solid angle must also account for the asymptotic area element.

\begin{table}[tbp]
\centering
\caption{Horizon radius, photon sphere and critical impact parameter in units of the mass parameter. The two columns for each quantity keep the first and the second perturbative orders, respectively.}
\label{tab:orbits}
\begin{tabular*}{.93\linewidth}{@{\extracolsep{\fill}}lrrrrrr}
\toprule
&\multicolumn{2}{c}{$\rh/M$}&\multicolumn{2}{c}{$\rp/M$}&\multicolumn{2}{c}{$\bc/M$}\\
\cmidrule(lr){2-3}\cmidrule(lr){4-5}\cmidrule(lr){6-7}
Vacuum & First & Second & First & Second & First & Second\\
\midrule
Timelike &1.988654&1.988850&2.988166&2.988063&5.185058&5.184931\\
Null &1.991085&1.991229&2.990913&2.990851&5.187986&5.187909\\
Spacelike &1.992717&1.992827&2.992724&2.992683&5.189863&5.189813\\
\bottomrule
\end{tabular*}
\end{table}

Table~\ref{tab:orbits} gives the radii and critical impact parameters obtained by expanding the orbit and horizon equations with the parameters in \eq{numbers}. The second order term reduces the magnitude of the first horizon displacement by $1.51$--$1.73\%$. In contrast, it increases the displacement of the photon sphere by $0.56$--$0.87\%$ and the change of the critical impact parameter by $0.80$--$1.15\%$.

\pair{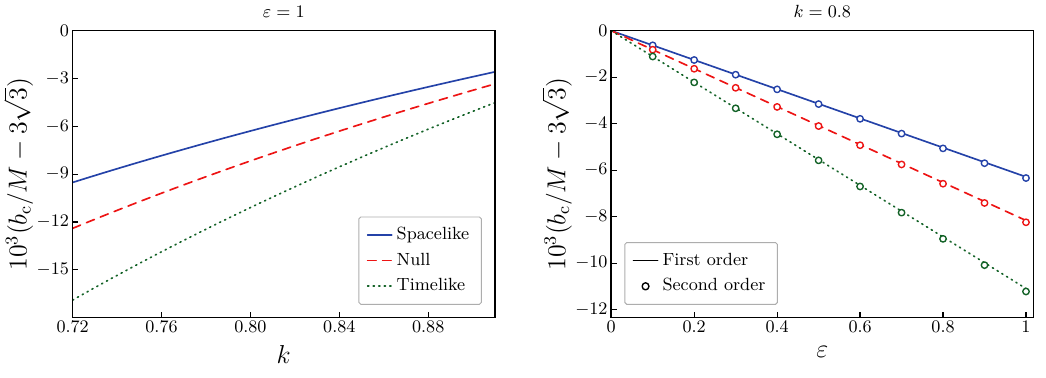}{Change in the critical impact parameter with the asymptotic solid angle on the left and with the expansion parameter on the right. The circles include the second order correction.}{shiftFig}

In the left panel of \fig{shiftFig}, $q$ varies with $k$ according to Table~\ref{tab:vev}. Over the interval shown, the three critical impact parameters approach their Schwarzschild value as the deficit decreases. For the spacelike case, the requirement $q^2>0$ restricts the range of $k$, as it is natural to expect. In the right panel the three curves coincide at $\ep=0$ but have distinct slopes there. The second order correction preserves their ordering.

\subsection{Massive particles and marginal stability}

For a circular timelike orbit at a given $r$, we require $V_1=E^2$ and $V_1'=0$ at fixed $L$. Solving the two equations gives
\begin{equation}
 E^2=\frac{2A^2}{2A-rA'},\qquad L^2=\frac{r^3 A'}{2A-rA'} .
 \label{circular}
\end{equation}
The denominator in \eq{circular} vanishes at the photon sphere. Outside it the orbital angular frequency measured in $t$ is $\Omega_\phi=\dot\phi/\dot t=\sqrt{A'/(2r)}$. A stable orbit has $V_1''>0$. At the innermost stable circular orbit (ISCO), substituting \eq{circular} into $V_1''=0$ yields~\cite{Bardeen1972,Rezzolla2014}
\begin{equation}
 3AA'+rAA''-2rA'^2=0 .
 \label{iscocond}
\end{equation}
For the background in \eq{seed}, the left hand side of \eq{iscocond} is $h(r-3h)/r^3$. Perturbing its zero and evaluating the angular frequency at the displaced orbit gives
\begin{align}
 \ri&=3h-\ep\frac{27p+19u}{9h}+O(\ep^2),\label{risco}\\
 \Omega_{\mathrm{ISCO}}&=\frac{1}{6\sqrt6 M}
 \left[1+\ep\frac{21p+16u}{18h^2}\right]+O(\ep^2).\label{omisco}
\end{align}
Equations~\eqref{risco} and~\eqref{omisco} give $\ri/M=5.97914,5.98446,5.98789$. The corresponding frequencies are $M\Omega_{\mathrm{ISCO}}=0.068352,0.068276,0.068227$, respectively. In all three cases, the ISCO moves inward and its frequency increases. In particular, the combinations in Eqs.~\eqref{bcrit} and~\eqref{risco} are linearly independent. Given the mass, the critical impact parameter and the ISCO radius would in principle separate $p$ from $u$. The individual microscopic couplings remain degenerate.

Let $\delta_Y=Y/Y_0-1$ denote the fractional change of a quantity $Y$ relative to \eq{seed} at fixed $M$ and $k$. We use $\delta_{\rm sh}=\bc/(3\sqrt3 M)-1$ for the shadow at fixed angular mass scale. Eliminating $p$ and $u$ between Eqs.~\eqref{bcrit}, \eqref{risco} and~\eqref{omisco} yields
\begin{equation}
4\delta_{\Omega_{\mathrm{ISCO}}}+12\delta_{\ri}-11\delta_{\rm sh}=O(\ep^2).
 \label{iscotest}
\end{equation}
Within the accuracy of \eq{iscotest}, the shifts of the two radii fix the frequency shift of the marginally stable orbit. The result uses only the radial powers in $A$ and is insensitive to $N$.

\subsection{Capture and return at fixed energy and angular momentum}

To follow a trajectory through a turning point, let $z=M/r$ and $\ell_L=L/M$. From \eq{radgeo} we obtain
\begin{equation}
\left(\frac{\dd z}{\dd\phi}\right)^2=\mathcal P(z),\qquad
\mathcal P(z)=\frac{E^2-A(M/z)(\sigma+\ell_L^2z^2)}{\ell_L^2N^2(M/z)} .
\label{trajectory}
\end{equation}
Differentiating \eq{trajectory} gives $\dd^2z/\dd\phi^2=\mathcal P'(z)/2$, where the derivative now acts on $z$. We integrate the latter equation starting from $r=8M$ and $\phi=0$ with positive $\dd z/\dd\phi$. Each trajectory ends at the outer horizon or at the first return to $8M$. We use the same conserved quantities and initial areal radius for the three metrics. The local incidence angles can differ slightly because $A(8M)$ differs.

\pair{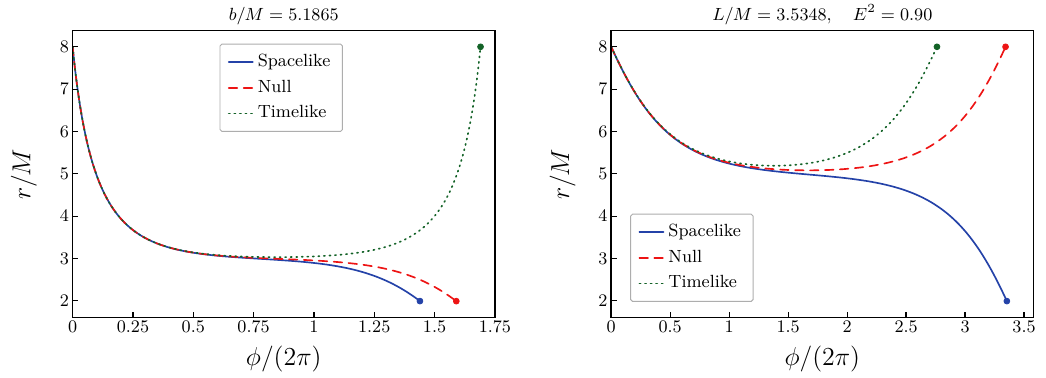}{Initially ingoing light rays on the left and massive particles on the right. In both panels the legend identifies the vacuum. The dots mark arrival at the horizon or the first return to the initial radius.}{orbitFig}

For the light ray in \fig{orbitFig}, $\mathfrak b/M=5.1865$ lies between the timelike and null entries of Table~\ref{tab:orbits}. Only the timelike configuration admits a turning point, at $r/M\simeq3.03086$. The same ray is captured for the null and spacelike vacua. In the right panel, the prescribed $E^2=0.90$ and $L/M=3.5348$ give turning points at $r/M\simeq5.19023$ and $5.08108$ for the timelike and null cases, respectively. Both particles return to $8M$. The spacelike configuration admits a plunge. Since $E<1$ in this example, return refers to the starting radius of a bound trajectory.

For \fig{orbitFig}, we get the metric through first order and integrated the equation for $\dd^2z/\dd\phi^2$ with the fourth order Runge--Kutta method. Halving the angular step from $10^{-3}$ to $5\times10^{-4}$ changed the final angles by less than $1.1\times10^{-7}$ radians.

The origin of the different outcomes can be seen directly in \eq{radgeo}. An ingoing particle from $8M$ encounters the outermost simple zero of $E^2-A(\sigma+L^2/r^2)$ and turns back. If this function remains positive down to the horizon, the particle crosses it. For the timelike, null and spacelike vacua, respectively, the numbers of simple zeros between the horizon and $8M$ are $(2,0,0)$ for light and $(2,2,0)$ for massive particles. These numbers persist through sixth order. For light, Table~\ref{tab:orders} shows why the choice of impact parameter matters. Outside the narrow interval between the smallest and largest critical values, all three rays have the same fate.

\section{Quasinormal modes and time evolution}\label{waves}

\subsection{Scalar equation and the eikonal limit}

We now turn to the propagation of a minimally coupled massless scalar field $\varphi$ in the geometries obtained above. Neglecting its backreaction, we have $\Box\varphi=0$. Let $Y_{\ell m_\phi}$ denote a spherical harmonic with angular index $\ell\ge0$ and azimuthal integer $-\ell\le m_\phi\le\ell$. Substituting $\varphi=\psi_\ell(t,r)Y_{\ell m_\phi}(\theta,\phi)/r$ into the wave equation, and introducing the tortoise coordinate $r_*$ through $\dd r_*/\dd r=N/A$, gives
\begin{equation}
\frac{\partial^2\psi_\ell}{\partial t^2}-\frac{\partial^2\psi_\ell}{\partial r_*^2}
+\mathcal V_\ell(r)\psi_\ell=0,\qquad
\mathcal V_\ell=\frac{A\ell(\ell+1)}{r^2}+\frac{C}{r}\frac{\dd C}{\dd r},\qquad C=\frac{A}{N}.
\label{master}
\end{equation}
The second term of the potential in \eq{master} follows from differentiating the factor $1/r$ in the field decomposition. For the exact conical metric, $C=\sqrt{k}f$ and $r_*=[r+h\ln(r/h-1)]/\sqrt{k}$ up to a constant. Its potential is $f[\ell(\ell+1)/r^2+kh/r^3]$, in agreement with the test field description of Schwarzschild-like bumblebee geometries~\cite{OliveiraQNMs,ZhangTails}. In fact, dividing the radial equation by $k$ gives the Schwarzschild scalar equation with rescaled frequency $\widetilde\omega=\omega/\sqrt{k}$ and effective angular index $\widetilde\ell(\widetilde\ell+1)=\ell(\ell+1)/k$~\cite{ZhangTails}. Based on this, a change in $k$ affects the ringing even when the shadow is unchanged. This rescaling ceases to apply to the radial profiles in \eq{threeprofiles}.

For the convention $\psi_\ell=e^{-i\omega t}\Psi_\ell(r)$, a quasinormal mode is ingoing at the horizon, $\Psi_\ell\sim e^{-i\omega r_*}$ as $r_*\to-\infty$, and outgoing at infinity, $\Psi_\ell\sim e^{i\omega r_*}$ as $r_*\to+\infty$~\cite{Leaver1985,Berti2009,Konoplya2011}. The real part of $\omega$ gives the oscillation frequency, and $-\operatorname{Im}\omega$ gives the decay rate for a damped mode. The large distance behavior is $r_*=[r+2M\ln(r/2M)]/\sqrt{k}+O(1)$. Both the asymptotic slope and the logarithm enter the outgoing phase.

Before computing the frequencies, let us examine the possibility of growing modes. Write $\partial_*=\partial/\partial r_*$ and $\mathcal D_*=\partial_*-C/r$. Since $\partial_*(C/r)=CC'/r-C^2/r^2$, the radial operator in \eq{master} is $\mathcal D_*^\dagger\mathcal D_*+A\ell(\ell+1)/r^2$, where the adjoint is taken with measure $\dd r_*$. Suppose that $\operatorname{Im}\omega>0$. Both quasinormal boundary conditions give exponential decay at their respective ends. Integrating by parts, we obtain~\cite{Ishibashi2003,Kimura2018}
\begin{equation}
\omega^2\int_{-\infty}^\infty |\Psi_\ell|^2\dd r_*
=\int_{-\infty}^\infty
\left(|\mathcal D_*\Psi_\ell|^2+\frac{A\ell(\ell+1)}{r^2}|\Psi_\ell|^2\right)\dd r_* .
\label{stability}
\end{equation}
The right hand side of \eq{stability} is real and nonnegative. A frequency in the upper half plane has either complex or strictly negative $\omega^2$, which excludes such a mode for every $\ell$, including the monopole. This conclusion applies to the test scalar on any of the regular static exteriors considered above. For coupled perturbations, however, Kase \textit{et al.}~\cite{Kase2018} found an instability near the horizon in the odd parity sector of the charged Schwarzschild solution of Ref.~\cite{Chagoya2016}. The scalar field on the same geometry obeys \eq{stability}. The coupled spectrum of \eq{action} depends on the terms quadratic in the vector and metric perturbations~\cite{MaiOdd,HeldZhang2023,Gannouji2026}.

In the eikonal limit, the maximum of the dominant term in $\mathcal V_\ell$ approaches the circular null orbit. Let $\Om=1/\bc$ and let $\Lam$ be the growth rate of a small radial displacement measured in $t$. Expanding \eq{radgeo} to second order about the orbit gives
\begin{equation}
\frac{\Lam}{\Om}=
\left.\frac{\sqrt{2A-r^2A''}}{\sqrt2\,N}\right|_{r=\rp}.
\label{lyap}
\end{equation}
For fixed overtone $j_{\rm o}=0,1,\ldots$ and large $\ell$, the scalar frequency is $\omega_{\ell j_{\rm o}}=(\ell+1/2)\Om-i(j_{\rm o}+1/2)\Lam+O(\ell^{-1})$~\cite{Cardoso2009,DolanOttewill2009}. Using \eq{rph} in \eq{lyap} gives
\begin{equation}
\frac{\Lam}{\Om}=\sqrt{k}\left[1-\ep\frac{4(3n+3p+5u)}{27h^2}\right]+O(\ep^2).
\label{ratiolyap}
\end{equation}
The shadow depends only on $A$, whereas the decay rate in \eq{ratiolyap} also depends on $n$. For example, the leading ratio $\sqrt{k}=0.89443$ becomes $0.89311$, $0.89345$ and $0.89367$ for the three configurations. In conjunction with Eqs.~\eqref{bcrit} and~\eqref{risco}, this ratio would allow one to infer $n$ at fixed $M$ and $k$. We restrict the geodesic correspondence to the scalar field. Gravitational perturbations may propagate along different characteristic cones~\cite{KonoplyaStuchlik2017}.

The appearance of $n$ allows us to relate the orbit to a property of the horizon. Since $3n+3p+5u=3(n+u)+(3p+2u)$ and $\Om=1/\bc$, Eqs.~\eqref{surface}, \eqref{bcrit} and~\eqref{ratiolyap} give
\begin{equation}
9\delta_{\Lam}+3\delta_{\rm sh}-4\delta_{\kappa_{\mathrm H}}=O(\ep^2),
\label{horizontest}
\end{equation}
where $\Lambda_{\mathrm{ph},0}=\sqrt{k}/(3\sqrt3 M)$ and $\kappa_0=\sqrt{k}/(4M)$ are the reference values. For instance, when $xy=0$, \eq{surface} implies that the fractional change of the instability rate is minus one third of the shadow shift at this order. For scalar perturbations, \eq{horizontest} relates the shadow and the surface gravity to the decay rate only in the eikonal limit.

\subsection{Frequency domain calculation}

For the quadrupole, the second term of the potential in \eq{master} also contributes appreciably. We solve the full radial equation for $\ell=2$ and $j_{\rm o}=0$.

At a given order in $\ep$, we first locate the outer zero of $A$ and introduce $z=\rh/r$. In this coordinate, spatial infinity and the future horizon correspond to $z=0$ and $z=1$, respectively. Defining $g_z=\dd z/\dd r_*=-z^2C/\rh$, we write $\Psi_\ell=\exp(i\omega H_*)Y(z)$, where $\dd H_*/\dd r_*=w(z)=1-2z^2$. Near infinity, $H_*-r_*$ tends to a constant, whereas near the horizon $H_*+r_*$ tends to a constant. In this manner, the exponential accounts for the outgoing wave at infinity and the ingoing wave at the horizon, leaving $Y$ regular at both ends.

Writing $\zeta=i\omega$, the radial equation becomes
\begin{equation}
g_z Y''+g_z'Y'-\frac{\mathcal V_\ell}{g_z}Y
+\zeta(2wY'+w'Y)=\zeta^2\frac{1-w^2}{g_z}Y ,
\label{spectral}
\end{equation}
where primes in \eq{spectral} denote derivatives with respect to $z$. Both apparently singular coefficients have finite limits. In particular, $\mathcal V_\ell/g_z=[-N\ell(\ell+1)+z\,\dd C/\dd z]/\rh$, and $(1-w^2)/g_z=-4\rh(1-z^2)/C$ tends to $8\rh/(\dd C/\dd z)_{z=1}$ at the horizon. This form implements a regular slicing at both boundaries~\cite{Ansorg2016,Macedo2024}.

We use the Chebyshev points $z_i=[1-\cos(i\pi/d)]/2$ with $i=0,\ldots,d$, where $d$ is the polynomial degree. Replacing derivatives by differentiation matrices in \eq{spectral} yields a quadratic eigenvalue problem. Introducing the second unknown $\zeta Y$ converts it into a linear problem of dimension $2(d+1)$. We follow the Schwarzschild fundamental by decreasing $k$ from $1$ to $0.8$ in steps of $0.005$. At fixed $k=0.8$ we increase $\ep$ from zero to unity in steps of $0.025$. At each step the nearest root is the only one with $0.42<\operatorname{Re}(M\omega)<0.55$ and $0.04<-\operatorname{Im}(M\omega)<0.15$. For the geometries in Table~\ref{tab:qnm}, varying $d$ over $32$, $48$, $64$ and $80$ changes each component by less than $10^{-10}$. Other modes of the same nonselfadjoint operator may have a different spectral sensitivity~\cite{Jaramillo2021}.

\begin{table}[tbp]
\centering
\caption{Fundamental frequency of the massless scalar quadrupole. The first two numerical columns give the spectral and time domain results for the first order geometry. The last column includes the second order correction to the metric.}
\label{tab:qnm}
\begin{tabular*}{.98\linewidth}{@{\extracolsep{\fill}}lccc}
\toprule
Geometry & $M\omega$ from \eq{spectral} & $M\omega$ from evolution & $M\omega$ at second order\\
\midrule
Schwarzschild & $0.483644-0.096759i$ & $0.483644-0.096758i$ & $0.483644-0.096759i$\\
Conical & $0.481216-0.086453i$ & $0.481216-0.086452i$ & $0.481216-0.086453i$\\
Timelike & $0.482284-0.086503i$ & $0.482284-0.086503i$ & $0.482291-0.086509i$\\
Null & $0.482004-0.086489i$ & $0.482004-0.086489i$ & $0.482008-0.086493i$\\
Spacelike & $0.481824-0.086480i$ & $0.481824-0.086480i$ & $0.481827-0.086483i$\\
\bottomrule
\end{tabular*}
\end{table}

The Schwarzschild frequency in Table~\ref{tab:qnm} coincides with the value reported in Ref.~\cite{Dolan2007}. At fixed $k$, all three deformations increase the oscillation frequency. The largest increase occurs for the timelike vacuum, which also gives the smallest $\bc$. The conical geometry accounts for most of the reduction in damping relative to Schwarzschild. Each deformation slightly increases the damping rate relative to the cone.

\pair{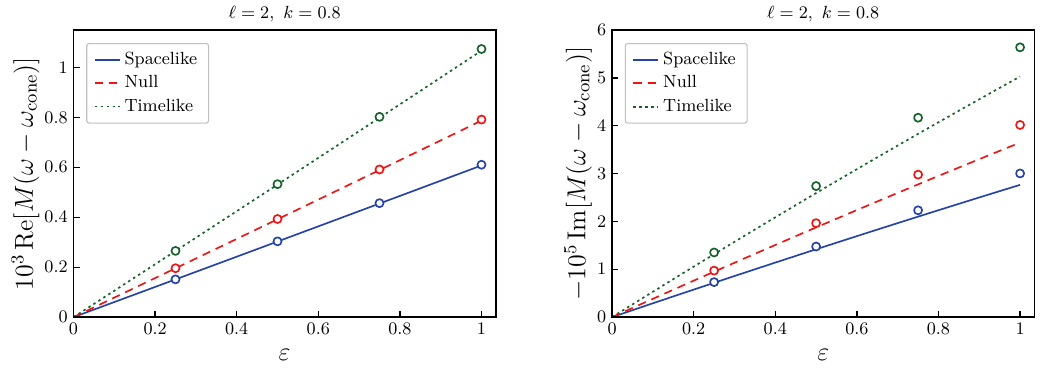}{Oscillation frequency on the left and decay rate on the right, measured relative to the conical geometry. The lines use the first order metric. The circles include the second order correction.}{freqFig}

Let $\omega_{\mathrm{cone}}$ denote the frequency of the reference conical geometry. The curves in \fig{freqFig} use $\ep$ as a continuous parameter. Solving the wave equation on a truncated metric gets higher powers of $\ep$ generated by the wave operator itself. One can isolate the strictly linear result by differentiating the eigenfrequency at $\ep=0$. For the timelike, null and spacelike vacua, respectively, the values of $\dd(M\omega)/\dd\ep$ are approximately $(1.0571-0.0534i)\times10^{-3}$, $(0.7811-0.0385i)\times10^{-3}$ and $(0.6037-0.0291i)\times10^{-3}$. They were obtained by a centered difference with step $10^{-3}$. At $\ep=1$, including the second order metric changes the shift in the real frequency by less than $0.7\%$. For the much smaller shift in the damping rate, the corresponding changes are $12.2\%$, $10.1\%$ and $8.6\%$. These percentages refer to the shifts relative to $\omega_{\mathrm{cone}}$.

Using the metrics of Appendix~\ref{second} at $\ep=1$, we find that from third through sixth order the real and imaginary parts of $M\omega$ differ from their second order values by less than $1.78\times10^{-6}$ and $1.44\times10^{-6}$, respectively. At each order, the separation between the real parts for any two vacua exceeds $1.79\times10^{-4}$, more than a hundred times the variation beyond second order.

\subsection{Time evolution of a localized pulse}

How does the small difference between the frequencies in Table~\ref{tab:qnm} manifest itself in a localized pulse? To address this question, we evolve \eq{master} in the time domain~\cite{Gundlach1994}. For each geometry we set $r_*=0$ at $r=3M$ and prescribe $\psi_2(0,r_*)=\exp[-r_*^2/(2w_0^2)]$ and $\partial_t\psi_2(0,r_*)=0$, with $w_0=1.5M$. We extract the field at $r_*=10M$. The domain extends from $-160M$ to $160M$, and the last sample is at $t=120M$. No signal from the pulse can propagate to either numerical boundary and return to the extraction point during this interval.

Let $\mathcal L_{(j)}$ denote a centered approximation of order $j$ to $\partial_{r_*}^2-\mathcal V_2$. If $\psi^i$ is the grid vector at $t=i\Delta t$, the Taylor expansion about this time gives
\begin{equation}
\psi^{i+1}=2\psi^i-\psi^{i-1}+(\Delta t)^2\mathcal L_{(4)}\psi^i
+\frac{(\Delta t)^4}{12}\mathcal L_{(2)}^2\psi^i .
\label{scheme}
\end{equation}
Time symmetry gives $\psi^{-1}=\psi^1$ for the first step of \eq{scheme}. We use $\Delta t=0.8\Delta r_*$ and $\Delta r_*/M=0.10,0.05,0.025$. On a common grid with spacing $0.08M$, the ratio of the discrete $L^2$ norms of successive waveform differences is $16.002$ for each background. Halving the spacing reduces the error by the factor expected for fourth order convergence.

\pair{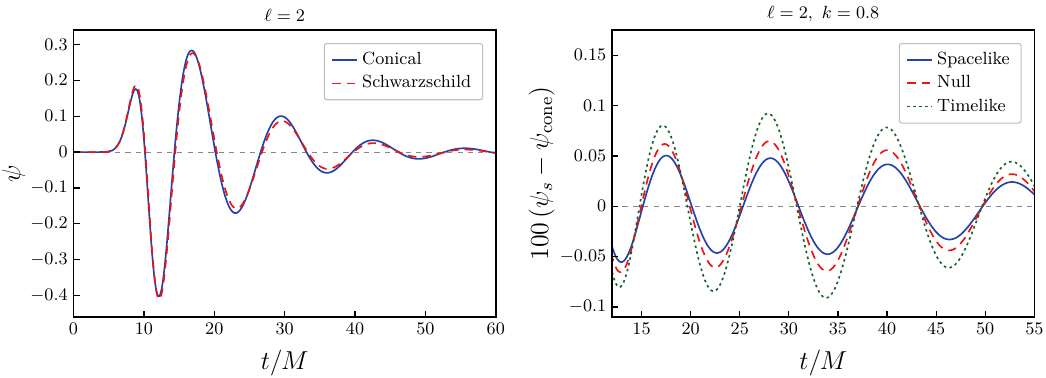}{Time evolution of the scalar quadrupole in the Schwarzschild and conical geometries on the left. The right panel shows the signed differences from the conical waveform for the three vacua.}{waveFig}

The left panel of \fig{waveFig} displays the separation in phase and amplitude caused by the solid angle. To identify the smaller contribution from the change in the VEV, the right panel shows the difference $\psi_s-\psi_{\mathrm{cone}}$ at the same value of $t/M$, where the subscript denotes the asymptotic vacuum. For the timelike, null and spacelike vacua, the respective maxima of $|\psi_s-\psi_{\mathrm{cone}}|$ are $9.22\times10^{-4}$, $6.54\times10^{-4}$ and $5.53\times10^{-4}$ in the normalization of the initial pulse. The alternating sign reflects the phase difference accumulated by two damped oscillations.

We sample the waveform on the finest grid every $0.08M$. Over $50\le t/M\le85$ we fit two damped sinusoids, allowing the frequency, decay rate, amplitude and phase of each to vary~\cite{Berti2007,Baibhav2023}. The more rapidly damped sinusoid accommodates the transient contribution without assigning it to a particular overtone. Moving the start of a window of width $35M$ between $40M$ and $55M$ in steps of $5M$ changes either component of the fitted fundamental by less than $4\times10^{-6}$ in units of $M^{-1}$. The fitted frequencies are given in the second numerical column of Table~\ref{tab:qnm}.

\section{Bounds from orbital precession, the shadow and the Shapiro delay}\label{bounds}

\subsection{Pericenter advance of S2}

Let $\chi=k^{-1/2}-1$ denote the fractional change of the radial scale at infinity. For a reference Kepler orbit of semimajor axis $a_{\rm orb}$ and eccentricity $e$, the semilatus rectum is $\mathfrak p=a_{\rm orb}(1-e^2)$. We work to first order in $M/\mathfrak p$ at fixed $p/M^2$, $u/M^2$ and $n/M^2$. We set $\ep=1$ when quoting numerical intervals. The metric coefficient $p$ has dimensions of length squared and must be distinguished from the orbital length $\mathfrak p$.

To keep the eccentricity dependence explicit, introduce $\rho=1/r$ and the rescaled angle $\vartheta=\sqrt{k}\,\phi$. Differentiating \eq{radgeo} gives the leading Binet equation
\begin{equation}
\frac{\dd^2\rho}{\dd\vartheta^2}+\rho
=\frac{1}{\mathfrak p}+3M\rho^2-\frac{p}{M\mathfrak p}\rho
+O\left(\frac{M^2}{\mathfrak p^3}\right).
\label{binet}
\end{equation}
In obtaining \eq{binet} we used $\mathfrak p=L^2/M$ to define the reference Kepler ellipse. Corrections to the constant forcing from using measured turning points instead have no resonant part at this order. The terms involving $u$ and $n$ are one order higher for a weakly bound orbit. Substitution of $\rho_0=(1+e\cos\vartheta)/\mathfrak p$ into the right hand side of \eq{binet} gives a resonant term proportional to $e(6M-p/M)\cos\vartheta/\mathfrak p^2$. Let the oscillating part be $e\cos[(1-\delta)\vartheta]/\mathfrak p$, where $\delta$ is the fractional frequency shift in $\vartheta$. Its substitution on the left gives $2\delta e\cos\vartheta/\mathfrak p$ to first order. Matching the resonant terms fixes $\delta=3M/\mathfrak p-p/(2M\mathfrak p)$. The change in $\phi$ between successive pericenters is $2\pi/[\sqrt{k}(1-\delta)]$. Subtracting $2\pi$ gives
\begin{equation}
\Delta\phi=2\pi\chi+(1+\chi)\left(\frac{6\pi M}{\mathfrak p}
-\frac{\pi p}{M\mathfrak p}\right)+O\left(\frac{M^2}{\mathfrak p^2}\right).
\label{advance}
\end{equation}
The first contribution in \eq{advance} measures the conical excess in the azimuth of a complete radial cycle, with $\phi$ assigned period $2\pi$. For $k=1$ and $p=0$, the usual GR advance follows~\cite{Will2014}. The $p=0$ result at general $k$ gives the conical dependence studied in Refs.~\cite{Casana,AAtests26}. In particular, the correction due to $p$ is suppressed by the orbital size, while the first term is independent of it.

Define $f_{\rm SP}=\Delta\phi/(6\pi M/\mathfrak p)$ at the order maintained in \eq{advance}. The combination constrained at fixed orbital elements is
\begin{equation}
f_{\rm SP}-1=\left(1+\frac{\mathfrak p}{3M}\right)\chi
-(1+\chi)\frac{p}{6M^2} .
\label{fsp}
\end{equation}
For S2, the parameters reported in Ref.~\cite{GRAVITY2020} give $\mathfrak p/M\simeq5331$. In the S2 fit including a prior on the astrometric zero points of the NAOS--CONICA (NACO) instrument, the GRAVITY Collaboration obtained $f_{\rm SP}=0.918\pm0.128$~\cite{GRAVITY2024}. We use the fit to S2 alone because the coefficient of $\chi$ in \eq{fsp} depends on the semilatus rectum of each orbit.

When $|p|/(6M^2)$ is negligible compared with the precession uncertainty, the quoted interval gives $-1.18\times10^{-4}\lesssim\chi\lesssim2.59\times10^{-5}$. Equivalently, using $k^{-1}-1=2\chi+\chi^2$ in \eq{seed}, we obtain the conditional range
\begin{equation}
-2.36\times10^{-4}\lesssim
\frac{x(s+q^2)}{\alpha+ys}\lesssim5.17\times10^{-5}.
\label{boundcone}
\end{equation}
Equation~\eqref{boundcone} constrains the combination of the asymptotic radial amplitude and the effective coupling. It cannot determine the sign of $s$ independently of $q$. The analysis omitting NACO astrometry gives $f_{\rm SP}=1.016\pm0.226$~\cite{GRAVITY2024}, which permits a wider interval. A fit of the conical spacetime to the astrometric and spectroscopic measurements would have to infer the mass, the distance and the orbital elements in the same geometry.

\subsection{The shadow of Sagittarius A*}

For a fixed angular mass scale, \eq{bcrit} gives the fractional shift of the shadow radius,
\begin{equation}
\delta_{\rm sh}=-\ep\frac{3p+2u}{18M^2}+O(\ep^2),
\label{delta}
\end{equation}
where $p$ and $u$ are given by Eqs.~\eqref{pp} and~\eqref{uu}. For the pure cone, $\delta_{\rm sh}=0$ at any $k$, whereas the pericenter advance in \eq{advance} takes into account its dependence on the solid angle~\cite{XuEHT,Vagnozzi2023}.

For the \texttt{eht-imaging} reconstruction with a general relativistic magnetohydrodynamic model of the emission, the Event Horizon Telescope (EHT) Collaboration reported $\delta_{\rm sh}=-0.08\pm0.09$ for the Very Large Telescope Interferometer (VLTI) prior and $\delta_{\rm sh}=-0.04^{+0.09}_{-0.10}$ for the Keck prior~\cite{EHTMetric2022}. Translating these $68\%$ intervals with \eq{delta} yields $-0.18\lesssim(3p+2u)/M^2\lesssim3.06$ and $-0.90\lesssim(3p+2u)/M^2\lesssim2.52$, respectively. The two priors refer to the same images. The intervals must be interpreted separately and restricted to the domain where the expansion is accurate.

\pair{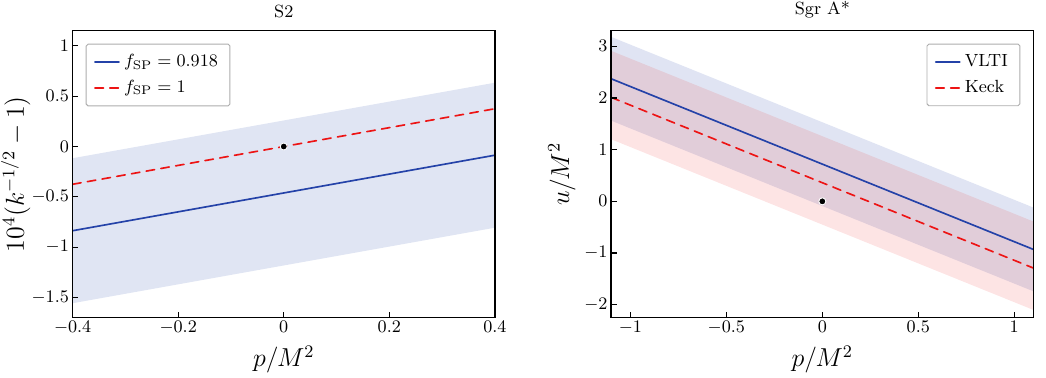}{Conditional intervals from the precession of S2 on the left and the shadow of Sagittarius A* on the right. The dashed line on the left gives the general relativistic precession. The two bands on the right correspond to alternative mass and distance priors. The dots indicate the Schwarzschild values.}{constraintsFig}

The slope of the band in the left panel of \fig{constraintsFig} follows from the opposite signs of the two terms in \eq{fsp}. In the right panel an increase in $p$ can be compensated by a decrease in $u$. The field equations further restrict the allowed points in these planes. For example, Eqs.~\eqref{seed}, \eqref{pp} and~\eqref{uu} imply that both $p$ and $u$ vanish as $k$ approaches unity at fixed finite couplings and nonzero $W$.

It is important to mention that $M$ is defined by the asymptotic redshift. A conical geometry can affect both the angular mass scale inferred from stellar orbits and the conversion of a measured ring diameter into a shadow radius. 


\subsection{The perihelia of Mercury and Saturn}\label{solarorb}

A smooth, spherically symmetric spatial vector must vanish at a regular stellar center. A radial field with strictly positive fixed norm cannot satisfy this condition throughout the interior. For the planetary orbits considered in this section, we assume that the solar exterior is described by \eq{newmetric}. Extending this solution to the center requires a matter distribution and matching conditions at the stellar surface.

We use the subscript $\odot$ for the Sun in Secs.~\ref{solarorb} and~\ref{cassini}. In a given theory the potential fixes $s_\odot=s$ and $b_\odot=b$ for a nonzero norm. The couplings are also common to the two sources. In contrast, the temporal amplitude is an integration constant. Identifying $q_\odot$ with the value of $q$ for Sagittarius A* requires boundary conditions relating the two exteriors.

For a planet $i$ with radial period $\mathcal T_i$ between successive perihelia, let $\mu_i=M_\odot/[a_i(1-e_i^2)]$, where $a_i$ and $e_i$ are the semimajor axis and eccentricity. Define $P_\odot=p_\odot/M_\odot^2$ and $\chi_\odot=k_\odot^{-1/2}-1$. The measured advance includes planetary perturbations, the solar quadrupole and relativistic effects~\cite{Pitjeva2013,Verma2014,Park2017,Park2021}. We therefore use the supplementary rate $\delta\dot\varpi_i$, where $\varpi_i$ is the longitude of perihelion. Subtracting the GR contribution in \eq{advance} and dividing by the period gives, to the order maintained,
\begin{equation}
\delta\dot\varpi_i=\frac{2\pi}{\mathcal T_i}
\left[(1+3\mu_i)\chi_\odot-\frac{\mu_i}{2}(1+\chi_\odot)P_\odot\right].
\label{solarrate}
\end{equation}
In applying \eq{solarrate}, we hold the published orbital elements fixed and attribute the supplementary precession to the exterior metric. We assume that matter follows geodesics of this metric.

We use the orbital elements at the epoch J2000 and $M_\odot=1.476625$~km in geometrical units~\cite{IAUB3}. For the conversion to rates, we approximate the Kepler periods by the sidereal periods tabulated by the Jet Propulsion Laboratory~\cite{JPLOrbit,JPLPeriod}. The mixed terms in \eq{solarrate} therefore refer to a fixed reference period. A fit at that accuracy would have to distinguish the radial period from the sidereal one.

Let $C_i$ denote $2\pi/\mathcal T_i$ expressed in milliarcseconds per Julian century. Since one revolution contains $1.296\times10^9$ milliarcseconds, $C_i=1.296\times10^{11}/(\mathcal T_i/{\rm yr})$ in these units. Table~\ref{tab:solar} gives the conversion factors and the two intervals reported by Fienga \textit{et al.}~\cite{INPOP15a}.

\begin{table}[tbp]
\centering
\caption{Orbital factors and supplementary advances of the perihelia in INPOP15a. The last two columns use two criteria for the allowed change of the residuals after the fit. Rates are in milliarcseconds per Julian century.}
\label{tab:solar}
\begin{tabular*}{.96\linewidth}{@{\extracolsep{\fill}}lccccc}
\toprule
Planet & $\mathcal T_i$ (yr) & $\mu_i$ & $C_i$ & $35\%$ & $5\%$\\
\midrule
Mercury & $0.240847$ & $2.6625\times10^{-8}$ & $5.3810\times10^{11}$ & $0.0\pm3.1$ & $0.0\pm1.05$\\
Saturn & $29.4475$ & $1.0380\times10^{-9}$ & $4.4011\times10^9$ & $1.2\pm5.0$ & $0.05\pm0.20$\\
\bottomrule
\end{tabular*}
\end{table}

For Mercury, division of the first interval in Table~\ref{tab:solar} by $C_i(1+3\mu_i)$ gives
\begin{equation}
\left|\chi_\odot-1.3312\times10^{-8}(1+\chi_\odot)P_\odot\right|
\lesssim 5.76\times10^{-12}.
\label{mercury}
\end{equation}
The second criterion changes the right hand side of \eq{mercury} to $1.95\times10^{-12}$. The two widths correspond to alternative tolerances in the same ephemeris analysis. Neither width is a Gaussian standard deviation~\cite{INPOP15a,FiengaMinazzoli2024}.

If the term containing $P_\odot$ is negligible, the wider interval yields the sensitivity
\begin{equation}
\left|k_\odot^{-1}-1\right|
=\left|\frac{x(s_\odot+q_\odot^2)}{\alpha+ys_\odot}\right|
\lesssim1.15\times10^{-11}.
\label{solarcone}
\end{equation}
The scale of \eq{solarcone} agrees with the Mercury estimate of Casana \textit{et al.}~\cite{Casana}. For a mixed VEV, it is the squared radial component at infinity, $s_\odot+q_\odot^2$, that enters this result. In particular, the timelike configuration in \eq{schbee} remains unconstrained by this observable. For a spacelike VEV, $q_\odot^2+b_\odot^2\ge b_\odot^2$. Based on this preliminaries, \eq{solarcone} implies the necessary condition
\begin{equation}
\frac{|x|b_\odot^2}{|\alpha+yb_\odot^2|}\lesssim1.15\times10^{-11}
\qquad (s_\odot=b_\odot^2).
\label{spacelikeSolar}
\end{equation}
Equation~\eqref{spacelikeSolar} holds independently of the unknown temporal amplitude under the same solar assumptions. Put $\mathcal L_\odot=1.15\times10^{-11}$. Since $|\alpha+yb^2|\le|\alpha|+|y|b^2$, a sufficient condition for obtaining a finite upper limit on the norm from this estimate is $|x|>\mathcal L_\odot|y|$. In this case $b^2\lesssim\mathcal L_\odot|\alpha|/(|x|-\mathcal L_\odot|y|)$. For $x=0$ the conical contribution gives no information on $b$. For a null VEV the numerator in \eq{solarcone} reduces to $xq_\odot^2$. In contrast, for a timelike VEV the difference $q_\odot^2-b_\odot^2$ can vanish even when $b_\odot$ is large. In this sense, there is no analogous bound on the timelike norm alone. For fixed nondegenerate couplings, \eq{pp} also implies $p_\odot\to0$ as $k_\odot\to1$.

For Saturn, the wider interval gives $-8.63\times10^{-10}\lesssim\chi_\odot\lesssim1.41\times10^{-9}$ when the contribution of $P_\odot$ is negligible. Saturn is less sensitive to $\chi_\odot$, but the coefficient of $(1+\chi_\odot)P_\odot$ after division by $C_i(1+3\mu_i)$ is only $5.19\times10^{-10}$. Based on this, a cancellation in \eq{mercury} need not occur for Saturn. A simultaneous estimate would require including \eq{solarrate} in the planetary equations of motion and fitting the tracking data with their correlations~\cite{FiengaMinazzoli2024}.

\subsection{Shapiro delay at fixed endpoints}\label{shapiro}

Consider a static emitter at $r_{\rm E}$ and a static reflector at $r_{\rm R}$ with fixed angular separation. We follow a light ray with a single turning point. Since the derivation applies to any of the exteriors in \eq{newmetric}, we omit the solar subscript until Sec.~\ref{cassini}. On the equatorial plane, the null condition gives the optical line element
\begin{equation}
\dd t^2=\frac{1}{k}\left[
\frac{(1+\ep n/r^2)^2}{A^2}\dd r^2+
\frac{r^2}{A}\dd\vartheta^2\right],\qquad
\vartheta=\sqrt{k}\,\phi .
\label{optical}
\end{equation}
At $\ep=0$ let $r_0>3M$ be the radius of closest approach, $b_*=r_0/\sqrt{f(r_0)}$ and $\mathcal D_0(r)=1-b_*^2 f(r)/r^2$. The fraction of the squared optical length in the radial direction is $\mathcal D_0$, and the angular fraction is $1-\mathcal D_0$. For example, the time along either part of the unperturbed ray is obtained from $|\dd t|=|\dd r|/(\sqrt{k}f\sqrt{\mathcal D_0})$.

Let $T_{\rm rt}$ denote the round trip coordinate time. By Fermat's principle, the variation of the path gives no first order contribution to $T_{\rm rt}$ at fixed endpoints~\cite{Ashby2010}. Varying \eq{optical} along the unperturbed ray changes its radial coefficient by a fraction $2n/r^2-2A_1/f$ and its angular coefficient by $-A_1/f$, per unit $\ep$. Taking the square root and including both directions gives
\begin{equation}
\left.\frac{\dd T_{\rm rt}}{\dd\ep}\right|_0=
\frac{2}{\sqrt{k}}\sum_{i={\rm E,R}}\int_{r_0}^{r_i}
\frac{\dd r}{f\sqrt{\mathcal D_0}}
\left[\frac{n\mathcal D_0}{r^2}-\frac{1+\mathcal D_0}{2f}
\left(\frac{p}{r^2}+\frac{2Mu}{r^3}\right)\right] .
\label{fermat}
\end{equation}
Equation~\eqref{fermat} keeps the full dependence on $M/r$ at first order in $\ep$. A clock at the static emitter measures $\sqrt{A(r_{\rm E})}\,T_{\rm rt}$. This factor must also be varied for an absolute proper time measurement.

For example, let $r_{\rm E}=18M$, $r_{\rm R}=24M$ and $r_0=10M$ on the background in \eq{numbers}. The azimuthal separation is $2.787896$ radians. Keeping this angle fixed, we obtain from \eq{fermat} the values $-0.00369445$, $-0.00248111$ and $-0.00173382$ for $M^{-1}\dd T_{\rm rt}/\dd\ep|_0$ in the timelike, null and spacelike cases, respectively. For small positive $\ep$, the round trip is shorter than on the reference cone in all three cases, with the largest reduction for the timelike VEV.

At finite $\ep$, the prescribed angular separation determines a new turning point for each trajectory. Using the travel times at $\ep=\pm1/16$ to evaluate the derivative by centered differences gives a relative deviation below $2\times10^{-9}$ in all three cases. Holding $r_0$ fixed instead would displace the reflector.

\subsection{The conjunction signal and the Cassini measurement}\label{cassini}

In the weak field limit, the ray of Sec.~\ref{shapiro} approaches a straight chord on the reference cone. Let $b_0$ be the perpendicular distance from the origin to this chord in the plane $(r,\vartheta)$ with $M=p=n=u=0$ at the same $k$. Denote distance along that chord by $z$, measured from the perpendicular foot. Here, $r^2=b_0^2+z^2$ and $\dd r/\dd z=z/r$. At leading order the change in the one-way time element in \eq{optical} is
\begin{equation}
\dd t-\frac{\dd z}{\sqrt{k}}\simeq
\frac{\dd z}{\sqrt{k}}\left[
\frac{M}{r}\left(1+\frac{z^2}{r^2}\right)
-\frac{p}{2r^2}\left(1+\frac{z^2}{r^2}\right)
+\frac{nz^2}{r^4}\right].
\label{weakdelay}
\end{equation}
We display the leading mass term and the leading difference from the conical Schwarzschild time separately. In particular, the GR contributions of order $M^2$ have to be kept in an accurate reference model~\cite{Bertotti2008,Ashby2010}. The term $Mu/r^3$ enters one radial order beyond $p/r^2$ and $n/r^2$.

To see how the two inverse square corrections combine, use $\int_{-\infty}^{\infty}\dd z/r^2=\pi/b_0$ and $\int_{-\infty}^{\infty} z^2\dd z/r^4=\pi/(2b_0)$. In the mass term the finite endpoints must be kept. Its primitive, apart from $M/\sqrt{k}$, is $2\operatorname{arsinh}(z/b_0)-z/r$. Let $\Delta T$ be the excess round trip time over the massless reference cone. In superior conjunction, $M\ll b_0\ll r_{\rm E},r_{\rm R}$, \eq{weakdelay} yields the leading terms
\begin{equation}
\Delta T\simeq
\frac{4M}{\sqrt{k}}\left[\ln\left(\frac{4r_{\rm E}r_{\rm R}}{b_0^2}\right)-1\right]
+\frac{\pi(2n-3p)}{2\sqrt{k}\,b_0}.
\label{shap}
\end{equation}
The straight chord expansion also assumes $Mr_{\rm E}r_{\rm R}/[(r_{\rm E}+r_{\rm R})b_0^2]\ll1$ to suppress the effect of the bending of the ray on the expansion~\cite{Ashby2010}. The constant in \eq{shap} refers to fixed endpoints and areal radii. It drops out of the frequency shift when both radii are held fixed.

The Cassini experiment measured the frequency of a coherent radio link~\cite{Bertotti2003}. In a sequence of static configurations near conjunction, let $y_{\rm D}=-\dd\Delta T/\dd t$ denote the leading fractional frequency shift and $\dot b_0=\dd b_0/\dd t$. Neglecting the slow variation of the endpoint radii, \eq{shap} gives
\begin{equation}
y_{\rm D}\simeq\frac{8M}{\sqrt{k}}\frac{\dot b_0}{b_0}
+\frac{\pi(2n-3p)}{2\sqrt{k}}\frac{\dot b_0}{b_0^2}.
\label{doppler}
\end{equation}
The terms in \eq{doppler} vary differently during conjunction. For illustration, write $b_0^2=b_{\min}^2+v_\perp^2(t-t_{\rm c})^2$, where $v_\perp$ is a constant transverse speed and $b_{\min}$ is the minimum distance at $t=t_{\rm c}$. Define $\tau=v_\perp(t-t_{\rm c})/b_{\min}$. Apart from their constant amplitudes the two contributions are $g_1(\tau)=\tau/(1+\tau^2)$ and $g_2(\tau)=\tau/(1+\tau^2)^{3/2}$.

\pair{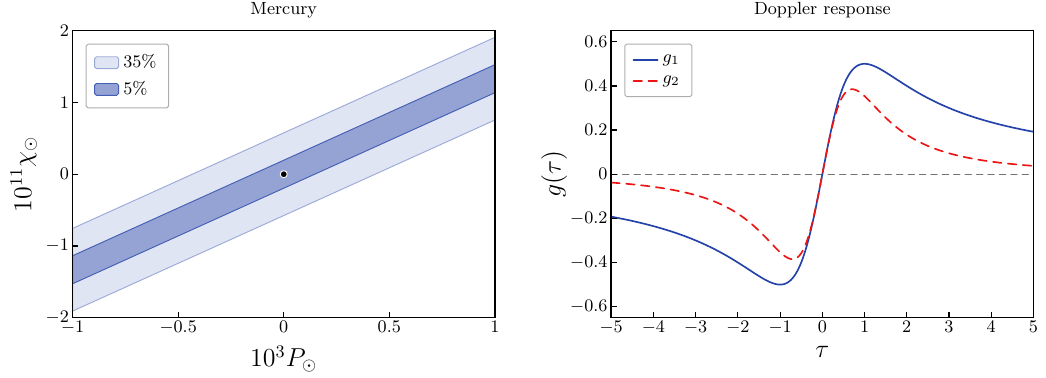}{Mercury perihelion intervals for the two INPOP15a criteria on the left. The dot marks the Schwarzschild values. The right panel compares the signed frequency shifts from the logarithmic and inverse distance contributions after removing their amplitudes.}{solarFig}

The left panel of \fig{solarFig} shows the compensation allowed by \eq{mercury}. In the right panel, the extrema occur at $|\tau|=1$ and $|\tau|=1/\sqrt{2}$, respectively. Both signals vanish at closest approach. In this manner, the time dependence can separate two contributions that a single value of the delay cannot distinguish. In particular, the combination $2n-3p$ in \eq{doppler} differs from $3p+2u$ in \eq{delta}.

For a single black hole one may also compare the propagation time at large radii with the instability of the photon orbit. Restoring the expansion parameter in the correction to \eq{doppler} and eliminating $u$ between Eqs.~\eqref{delta} and~\eqref{ratiolyap}, we obtain
\begin{equation}
\ep\frac{2n-3p}{M^2}=12\delta_{\rm sh}-18\delta_{\Lam}+O(\ep^2).
\label{delaytest}
\end{equation}
All three quantities in \eq{delaytest} must refer to the same exterior and mass normalization. In particular, a solar delay cannot be combined with the shadow of Sagittarius A* in this relation.

For the Sun, if the inverse distance contribution is negligible and the areal mass parameter and chord geometry are fixed independently, comparison of the logarithmic coefficient with the parametrized post-Newtonian expression $2M_\odot(1+\gamma_{\rm PPN})$ gives $\gamma_{\rm log}-1=2\chi_\odot$, where $\gamma_{\rm log}$ is the effective value of the light propagation parameter $\gamma_{\rm PPN}$ inferred from this coefficient. The measured $\gamma_{\rm PPN}-1=(2.1\pm2.3)\times10^{-5}$~\cite{Bertotti2003} corresponds to
\begin{equation}
\chi_\odot=(1.05\pm1.15)\times10^{-5}.
\label{cassiniresult}
\end{equation}
The uncertainty in \eq{cassiniresult} agrees in scale with the estimate of Ref.~\cite{AAtests26}. It is important to mention that the sensitivity $k_\odot^{-1}-1\lesssim6.2\times10^{-13}$ quoted in Ref.~\cite{Casana} uses the full travel time relative to a flat reference. That comparison includes a contribution proportional to the length of the link even at zero mass~\cite{AAgeneral26}.

For $p=n=u=0$, the coordinates $R_{\rm loc}=r/\sqrt{k}$ and $\vartheta=\sqrt{k}\phi$ bring the equatorial metric locally to Schwarzschild form with mass $M/\sqrt{k}$. A mass inferred entirely in these coordinates can absorb the factor $1/\sqrt{k}$ multiplying the logarithm in \eq{shap}. The periodicity of $\phi$ still affects a complete orbit. Notice that \eq{cassiniresult} is conditional on how distances and the mass are determined. Isolating $2n_\odot-3p_\odot$ would require fitting both terms in \eq{doppler} together with the spacecraft trajectory, clocks and propagation effects~\cite{Hees2012,FiengaMinazzoli2024}.

\section{Conclusions}\label{conclusions}

We investigated how the causal character of the bumblebee vacuum affected the motion of light around a static and spherically symmetric black hole. Initially, we derived the field equations without prescribing the norm of the vector. The radial vector equation determined its departure from the vacuum value in terms of the Ricci scalar and the radial eigenvalue of the Ricci tensor. In this manner, we eliminated the radial component of the one form while keeping its contribution to the metric equations.

At the minimum of the potential, the Schwarzschild geometry admitted a regular timelike field for arbitrary curvature squared couplings. At $x=1/4$, even a Coulomb term in the temporal component left this metric unchanged. In contrast, a closed one form could no longer support the conical solution of Casana \textit{et al.} when either curvature squared coupling was nonzero. For $y=0$ and $\gamma=-3\beta$, we obtained an exact conical black hole in which the bumblebee field strength compensated the curvature contribution. The solid angle and the couplings fixed the magnitude of the Coulomb amplitude. Under the assumptions of Appendix~\ref{app:fixed}, the Coulomb profile followed from the field equations themselves.

Timelike, null and spacelike vacua could sustain this same geometry. Even the complete trajectory of a photon could not distinguish them. However, when we allowed the norm to vary, the temporal component of the metric acquired corrections proportional to $r^{-2}$ and $r^{-3}$. For the examples considered, a photon with $\mathfrak b/M=5.1865$ returned to its initial radius in the timelike case and crossed the horizon in the other two. Remarkably, this distinction persisted through sixth order at fixed mass parameter and solid angle.

The curvature squared terms modified the horizon area, although their direct contributions to the surface gravity canceled at first order. Furthermore, we expressed the fractional change in the instability rate of the photon orbit in terms of the shifts in surface gravity and shadow radius. In the timelike example, the temperature shift changed sign between fifth and sixth order. The expansion left the direction of this small change unresolved at the chosen couplings.

For a minimally coupled massless scalar, we excluded exponentially growing modes for every angular index. The timelike vacuum gave the highest quadrupole oscillation frequency at each of the six metric orders. In the evolution of a localized pulse on the first order geometries, it also gave the largest departure from the conical waveform. Relative to the cone, the shift in the damping rate was more sensitive to the order of the metric than the frequency shift. Whether the same ordering held for coupled perturbations of the metric and the bumblebee field remained open.

Finally, the precession of S2 and the shadow of Sagittarius A* constrained distinct combinations of the metric coefficients. Assuming a solar exterior of the same form and a negligible contribution from $p_\odot$, we obtained the most restrictive limit on the solid angle from the perihelion of Mercury. For a spacelike VEV, this limit constrained a combination of the norm and the couplings independently of the temporal amplitude. For a timelike VEV, the two contributions could cancel. The leading departure from the conical Schwarzschild delay was proportional to $(2n_\odot-3p_\odot)/b_0$, where $b_0$ denoted the distance of the reference chord from the origin.

\section*{Acknowledgments}
A. A. Ara\'ujo Filho acknowledges financial support from the Conselho Nacional de Desenvolvimento Cient\'ifico e Tecnol\'ogico (CNPq), Grant No.~150223/2025-0. N. H is supported by the Conselho Nacional de Desenvolvimento Científico e Tecnológico (CNPq), grant No. 152891/2025-0.

\section*{Data availability}
The observational inputs are available in Refs.~\cite{EHTMetric2022,GRAVITY2020,GRAVITY2024,INPOP15a,Bertotti2003,JPLOrbit,JPLPeriod}. The numerical data supporting the figures and the codes used in the calculations are available from the author upon reasonable request.

\appendix

\section{The longitudinal operator on Schwarzschild spacetime}\label{longitudinal}

The perturbative action in Eq.~(2) of Ref.~\cite{AlfaiaQuadratic} contains the additional operator $-(\nabla_\mu B^\mu)^2/(2g_l)$, where $g_l$ is a constant. We now assume $1/g_l\ne0$. Its variation adds $g_l^{-1}\nabla^\nu(\nabla_\mu B^\mu)$ to \eq{beq}.

For the Schwarzschild metric, $R_{\mu\nu}=0$. At a smooth minimum with $X=s$, a stationary spherically symmetric field obeys $(r^2T')'=0$ and $(\nabla_\mu B^\mu)'=0$ in the open exterior. Since $\nabla_\mu B^\mu=(r^2 B^r)'/r^2$, the general solution of these two equations is $T=q+Q/r$ and $B^r=d_0 r/3+d_1/r^2$, where $d_0$ is the constant divergence and $d_1$ is a radial integration constant. The fixed norm condition needs that the follow identity be taken into account
\begin{equation}
\left(\frac{d_0r}{3}+\frac{d_1}{r^2}\right)^2
=\left(q+\frac{Q}{r}\right)^2+s\left(1-\frac{h}{r}\right).
\label{longid}
\end{equation}
The powers $r^2$ and $r^{-4}$ in \eq{longid} require $d_0=d_1=0$. The coefficient of $r^{-2}$ sets $Q=0$. For $h>0$ the two remaining coefficients require $s=q=0$. We empathize that a nonzero stationary spherical field at a fixed smooth minimum cannot support Schwarzschild when this operator is preseverded. In particular, the timelike solution in \eq{schbee} has $\nabla_\mu B^\mu=3b\sqrt{h}/(2r^{3/2})$, in conflict with the constant divergence required in this case. The argument assumes $X=s$ throughout the exterior and leaves solutions with varying norm unrestricted.

\section{Higher orders in the exterior geometry and its observables}\label{second}

The recursion in Eqs.~\eqref{recn}--\eqref{recf} determines the higher radial powers at fixed asymptotic data. To make the numerical solutions explicit, recall $v_r=M/r$. For each radial function $Z$ we write $Z=Z_0+\ep Z_1+\ep^2 Z_2+O(\ep^3)$. For the three signed norms with the couplings in \eq{numbers} we obtain
\begin{equation}
\begin{aligned}
A_2&=a_4 v_r^4+a_5 v_r^5+a_6 v_r^6,\\
(\sqrt{k}N)_2&=b_4 v_r^4+b_5 v_r^5,\\
(T/q)_2&=c_4 v_r^4+c_5 v_r^5 .
\end{aligned}
\label{secondfields}
\end{equation}
The dimensionless coefficients in \eq{secondfields} are listed in Table~\ref{tab:second}. The spherical line element at this order is obtained directly from \eq{diagonal} with $A=A_0+\ep A_1+\ep^2A_2$ and $\mathcal B=(1+\ep n/r^2+\ep^2[b_4v_r^4+b_5v_r^5])^2/(kA)$. The second order contribution to the norm is $X_2=2(x R_{r,1}+y R_1)/\lambda$, where $R_{r,1}$ and $R_1$ are the first order terms obtained by substituting \eq{Fone} and \eq{profiles1} into Eqs.~\eqref{rr}--\eqref{ro}. Notice that the second order field follows directly from \eq{regularB}.

\begin{table}[!htb]
\centering
\caption{Second order coefficients for the metric and vector at the three signed vacuum norms.}
\label{tab:second}
\begin{tabular*}{.86\linewidth}{@{\extracolsep{\fill}}lrrr}
\toprule
Coefficient & Timelike & Null & Spacelike\\
\midrule
$a_4$&$-0.0031666691$&$-0.0026021123$&$-0.0021420135$\\
$a_5$&$0.0307592285$&$0.0229965120$&$0.0178206709$\\
$a_6$&$-0.0598880554$&$-0.0432691200$&$-0.0327176711$\\
$b_4$&$-0.0126277302$&$-0.0090628480$&$-0.0068188978$\\
$b_5$&$0.0582510727$&$0.0420864000$&$0.0318233648$\\
$c_4$&$0.0033446943$&$0.0024003584$&$0.0018059712$\\
$c_5$&$-0.0116502145$&$-0.0084172800$&$-0.0063646730$\\
\bottomrule
\end{tabular*}
\end{table}

For completeness, let $\mathcal G(r,\ep)=\mathcal G_0(r)+\ep\mathcal G_1(r)+\ep^2\mathcal G_2(r)$ denote the function whose zero defines a given radius. We use $\mathcal G=A$ for the horizon and $\mathcal G=rA'-2A$ for the photon sphere. Let $r_{\rm c}=r_{\rm c}^{(0)}+\ep d_1+\ep^2 d_2$ with $\mathcal G_0(r_{\rm c}^{(0)})=0$ and $\mathcal G_0'(r_{\rm c}^{(0)})\ne0$. The first shift is $d_1=-\mathcal G_1/\mathcal G_0'$. At the next order, we obtain
\begin{equation}
d_2=-\frac{\mathcal G_2+d_1\mathcal G_1'+d_1^2\mathcal G_0''/2}{\mathcal G_0'} ,
\label{shift2}
\end{equation}
where all functions in \eq{shift2} are evaluated at $r_{\rm c}^{(0)}$. For the critical impact parameter one must also expand $r_{\rm c}/\sqrt{A(r_{\rm c})}$ at the displaced photon sphere. A direct substitution of only $A_2$ at the unperturbed orbit would omit the contributions involving $d_1$. The same procedure applied to $A'/(2N)$ yields the temperature corrections discussed after \eq{surface}.

To determine how the shadow and the surface gravity depend on the higher radial powers, we iterate Eqs.~\eqref{recn}--\eqref{recf} through $m=6$ using rational arithmetic. Each iteration removes the coefficient of $\ep^m$ from the three Euler equations while preserving all lower orders. To extend \eq{shift2}, let $r_{\rm c}^{[m-1]}$ denote the radius computed through order $m-1$, keeping $\ep$ explicit. Therefore, we have
\begin{equation}
d_m=-\frac{[\ep^m]\mathcal G(r_{\rm c}^{[m-1]},\ep)}
{\mathcal G_0'(r_{\rm c}^{(0)})},
\label{shiftm}
\end{equation}
where $[\ep^m]$ extracts the coefficient of $\ep^m$ and $\mathcal G$ now includes the metric through order $m$. Indeed, the only new contribution from the unknown displacement in \eq{shiftm} is $d_m\mathcal G_0'$. With both radii determined, we reexpand $\bc$ and $\kappa_{\mathrm H}$ to the same order. For either quantity $Y$, write $Y^{[m]}=\sum_{j=0}^{m}\ep^jY_j$, where $Y_j$ is its coefficient at order $j$.

\begin{table}[htbp]
\centering
\caption{Successive partial sums for the critical impact parameter and the fractional change in surface gravity. The corrections are evaluated at the couplings used for the trajectories.}
\label{tab:orders}
\begin{tabular*}{.97\linewidth}{@{\extracolsep{\fill}}crrrrrr}
\toprule
 &\multicolumn{3}{c}{$b_{\mathrm c}^{[m]}/M$}&\multicolumn{3}{c}{$10^5(\kappa_{\mathrm H}^{[m]}/\kappa_0-1)$}\\
\cmidrule(lr){2-4}\cmidrule(lr){5-7}
$m$&Timelike&Null&Spacelike&Timelike&Null&Spacelike\\
\midrule
1 & $5.1850583$ & $5.1879858$ & $5.1898630$ & $-11.765$ & $-10.000$ & $-8.696$\\
2 & $5.1849310$ & $5.1879089$ & $5.1898129$ & $-1.208$ & $-5.266$ & $-6.760$\\
3 & $5.1849309$ & $5.1879085$ & $5.1898124$ & $-6.737$ & $-7.420$ & $-7.581$\\
4 & $5.1849310$ & $5.1879085$ & $5.1898124$ & $-2.152$ & $-5.948$ & $-7.107$\\
5 & $5.1849308$ & $5.1879084$ & $5.1898124$ & $-8.291$ & $-7.561$ & $-7.543$\\
6 & $5.1849308$ & $5.1879084$ & $5.1898124$ & $3.890$ & $-4.957$ & $-6.954$\\
\bottomrule
\end{tabular*}
\end{table}

For $\ep=1$, the critical impact parameters in Table~\ref{tab:orders} change by less than $6\times10^{-7}M$ relative to second order at each of the subsequent orders. The smallest separation from the incident impact parameter used in \fig{orbitFig} exceeds $1.4\times10^{-3}M$. In contrast, $\kappa_{\mathrm H}$ depends on $A^\prime$ evaluated at the displaced horizon. In the timelike example, its sixth order correction exceeds the fifth in magnitude. Reducing $\ep$ to $0.1$ changes the timelike fractional shift from $-1.076031\times10^{-5}$ at order five to $-1.076019\times10^{-5}$ at order six. 

\section{Explicit radial equations before imposing a vacuum profile}\label{app:radial}

To derive the source terms in Sec.~\ref{deform}, we write $\mathcal I=\beta R^2+\gamma\sq+U^2/\lambda$, so that $\cL_1=Nr^2\mathcal I$. We regard $\mathcal I$ as a function of $R_t$, $R_r$ and $R_\Omega$. Define $\Pi_i=\partial\mathcal I/\partial R_i$ for $i=t,r,\Omega$. Differentiating with respect to the single angular variable includes both angular eigenvalues. We obtain
\begin{equation}
\begin{aligned}
\Pi_t&=2\beta R+2\gamma R_t+2yU/\lambda,\\
\Pi_r&=2\beta R+2\gamma R_r+2(x+y)U/\lambda,\\
\Pi_\Omega&=4\beta R+4\gamma R_\Omega+4yU/\lambda .
\end{aligned}
\label{pis}
\end{equation}
Introduce $\Pi=\Pi_t+\Pi_r$, $\Upsilon=2\Pi_t+\Pi_\Omega$, $\zeta_1=N'/N$ and $\zeta_2=N''/N$. Equation~\eqref{pis} and the difference of the first two Ricci eigenvalues give $\delta\mathcal I=\Pi\,\delta R_r-\Upsilon\,\delta(F\zeta_1)/r+\Pi_\Omega\,\delta[(1-F-rF')/r^2]$. In particular, at fixed $N$ the coefficients of $\delta F''$ and $\delta F'$ in $\delta\mathcal I$ are $-\Pi/2$ and $-\Pi(1/r+3\zeta_1/2)-\Pi_\Omega/r$, respectively. Integrating these terms by parts, it yields
\begin{equation}
\begin{aligned}
\cE_F[\cL_1]={}&-Nr^2\left(\Pi\zeta_2+\frac{\Upsilon\zeta_1}{r}+\frac{\Pi_\Omega}{r^2}\right) +\left[Nr^2\left\{\Pi\left(\frac1r+\frac{3\zeta_1}{2}\right)+\frac{\Pi_\Omega}{r}\right\}\right]'
-\frac12(Nr^2\Pi)'' .
\end{aligned}
\label{generalF}
\end{equation}
For the variation of the lapse, let $\mathcal J=3\Pi F'/2+\Upsilon F/r$. At fixed $F$ we have $\delta\mathcal I=-\Pi F\delta\zeta_2-\mathcal J\delta\zeta_1$. Using $\delta\zeta_i=[(\delta N)^{(i)}-\zeta_i\delta N]/N$ for $i=1,2$ and varying the volume element as well, we obtain
\begin{equation}
\cE_N[\cL_1]=r^2\left(\mathcal I+\Pi F\zeta_2+\mathcal J\zeta_1\right)
+(r^2\mathcal J)'-(r^2F\Pi)'' .
\label{generalN}
\end{equation}
On the conical metric in \eq{seed}, $N$, $r^2\Pi=4D(2P_0+J)$ and $r^2\Pi_\Omega=4D(2P_0+\gamma)$ are constant. In \eq{generalF}, the second derivative $(Nr^2\Pi)''$ therefore vanishes. The first derivative, however, gives $[Nr(\Pi+\Pi_\Omega)]'=-N(\Pi+\Pi_\Omega)$. Adding the algebraic term $-N\Pi_\Omega$, we obtain $\cE_F[\cL_1]=-N(\Pi+2\Pi_\Omega)$, as in \eq{sourcef}.

Substituting $F=k(1-h/r)$ into \eq{generalN} gives the two radial powers in \eq{sourcen}. Although $R$ and $\sq$ on this geometry are independent of $h$, the term $(r^2F\Pi)''$ maintains the mass dependence of $F$. Imposing the conical form in the action before variation would lose this contribution.

\section{When does the fixed vacuum norm imply a Coulomb profile?}\label{app:fixed}

In deriving \eq{coulomblapse} we specified $T$ and obtained a constant $N$. We now ask whether an additional radial dependence of $T$ and $N$ could give the same asymptotic data. We assume $X=s$, $B^r\ne0$ apart from isolated smooth zeros, $k>0$, $k\ne1$ and $\alpha xqW\ne0$. We also require $3hW+4x(1-4x)qQ\ne0$, where $Q$ denotes the coefficient of $1/r$ in $T$. Let $z=1/r$ and assume that the following series converge to the fields in a neighborhood of $z=0$,
\begin{equation}
\begin{aligned}
\sqrt{k}N&=1+\sum_{j\ge1}\nu_jz^j,\\
F&=k+\sum_{j\ge1}\varphi_jz^j,\\
T&=q+Qz+\sum_{j\ge2}\tau_jz^j .
\end{aligned}
\label{fixedseries}
\end{equation}
The constants $\nu_j$, $\varphi_j$ and $\tau_j$ in \eq{fixedseries} denote the coefficients of the inverse radius expansion at fixed couplings. The expansion parameter $\ep$ of Sec.~\ref{deform} does not enter this argument.

Initially, the only term of order $z^2$ in $U=xR_r+yR$ is $2yDz^2$. Since $U=0$ and $D\ne0$, we have $y=0$ and $R_r=0$. The first variation of $U^2$ vanishes identically. At order $z^0$, \eq{neq} gives $\alpha=k(W+xq^2)$ with $W=\alpha+xs$. At order $z$, \eq{feq} gives $W\nu_1=0$. Here, $\nu_1=0$ and the coefficient of $1/r$ in $A$ fixes $\varphi_1=-kh$.

Next, multiply \eq{feq} by $\sqrt{k}$. At order $z^2$ the two contributions are $-4W\nu_2$ and $-8D(3\beta+\gamma)$. At order $z^3$ the curvature contribution vanishes, as can also be seen from \eq{obstruct}. It follows that
\begin{equation}
\nu_2=-\frac{2D(3\beta+\gamma)}{W},\qquad \nu_3=0 .
\label{fixedlapse}
\end{equation}
Substituting \eq{fixedlapse} into $R_r=0$ and \eq{time} successively gives
\begin{equation}
\begin{aligned}
\varphi_2&=-6k\nu_2,&\qquad \varphi_3&=3kh\nu_2,\\
\tau_2&=-4xq\nu_2,&\qquad \tau_3&=\tfrac13(1-4x)Q\nu_2 .
\end{aligned}
\label{fixedcoeff}
\end{equation}
The remaining condition comes from \eq{neq}. Using \eq{fixedcoeff}, its coefficient at order $z^3$ reduces to
\begin{equation}
0=\frac{8k\nu_2}{3}\left[3hW+4x(1-4x)qQ\right].
\label{fixedcondition}
\end{equation}
By hypothesis the bracket in \eq{fixedcondition} is nonzero. We see that $\nu_2=0$ and $\gamma=-3\beta$. The coefficient of $z^2$ in \eq{neq} now gives $k(2x-1/2)Q^2=2\beta(1-k^2)$, precisely the second condition in \eq{balance}. In this vie a candidate with constant $N$, $F=k(1-h/r)$ and $T=q+Q/r$ already solves the full equations with these data.

To show that no further powers are allowed, suppose that the first difference from this candidate occurs at $z^j$, with $j\ge2$. Each radial derivative of this difference adds one power of $z$. In Eqs.~\eqref{generalF} and~\eqref{generalN}, the difference in the curvature squared contributions therefore starts at $z^{j+2}$. At order $z^j$, \eq{feq} multiplied by $\sqrt{k}$ gives $-2Wj\nu_j=0$. With $\nu_j=0$, the temporal equation gives $j(j-1)\tau_j=0$. Finally, \eq{neq} reduces to $2W(j-1)\varphi_j=0$. All three coefficients vanish, contradicting the assumed first difference.

The series terminates. If the functions are real analytic on the connected static exterior, equality near infinity extends throughout that region. The radial field follows from its norm, with regularity imposed separately through \eq{regularB}. This argument does not cover the case in which the bracket in \eq{fixedcondition} vanishes. It also excludes from consideration terms invisible to the power series, such as $\exp(-m_*r)$ for a positive inverse length $m_*$.

\renewcommand{\baselinestretch}{1.0}\normalsize
\setlength{\emergencystretch}{2em}
\raggedright
\bibliography{main}
\end{document}